\documentclass[sigconf,nonacm]{acmart}

\AtBeginDocument{}

\copyrightyear{2027}
\acmYear{2027}
\setcopyright{acmlicensed}
\acmConference[PASC '27]{Platform for Advanced Scientific Computing Conference}{June 28--30, 2027}{Lugano, Switzerland}
\acmBooktitle{PASC '27: Platform for Advanced Scientific Computing Conference}
\acmDOI{}
\acmISBN{}
\acmPrice{}

\usepackage{graphicx}
\usepackage{booktabs}
\usepackage{siunitx}
\DeclareSIUnit\batch{batch}
\DeclareSIUnit\sample{sample}
\usepackage{tikz}
\usetikzlibrary{arrows.meta,positioning,fit,backgrounds,calc,shapes.geometric,shapes.multipart,decorations.pathreplacing,decorations.pathmorphing}
\usepackage{pgfplots}
\pgfplotsset{compat=1.18}
\usepackage[acronyms,toc=false,nopostdot]{glossaries}
\glsdisablehyper
\usepackage{enumitem}
\usepackage{xcolor}
\usepackage{listings}

\newacronym{hpc}{HPC}{high-performance computing}
\newacronym{llm}{LLM}{large language model}
\newacronym{ai}{AI}{artificial intelligence}
\newacronym{mcp}{MCP}{Model Context Protocol}
\newacronym{cli}{CLI}{command-line interface}
\newacronym{api}{API}{application programming interface}
\newacronym{cpu}{CPU}{central processing unit}
\newacronym{gpu}{GPU}{graphics processing unit}
\newacronym{rdma}{RDMA}{remote direct memory access}
\newacronym{sst}{SST}{Sustainable Staging Transport}
\newacronym{doi}{DOI}{digital object identifier}
\newacronym{mpi}{MPI}{Message Passing Interface}
\newacronym{qos}{QoS}{quality of service}
\newacronym{pty}{PTY}{pseudo-terminal}
\newacronym{ci}{CI}{continuous integration}
\newacronym{ssh}{SSH}{secure shell}
\newacronym{olcf}{OLCF}{Oak Ridge Leadership Computing Facility}
\newacronym{cpe}{CPE}{Cray Programming Environment}
\newacronym{rocm}{ROCm}{Radeon Open Compute}
\newacronym{vni}{VNI}{virtual network identifier}

\begin{document}

\title{\textsc{Slurmtainer}: Safer Agentic Supercomputer Use in Userland}

\author{Jeffrey Kelling}
\orcid{0000-0003-1761-2591}
\affiliation{\institution{Helmholtz-Zentrum Dresden-Rossendorf (HZDR) and Chemnitz University of Technology}
  \city{Dresden}
  \country{Germany}}
\email{j.kelling@hzdr.de}

\author{Ren\'e Widera}
\orcid{0000-0003-1642-0459}
\affiliation{\institution{Helmholtz-Zentrum Dresden-Rossendorf (HZDR)}
  \city{Dresden}
  \country{Germany}}
\email{r.widera@hzdr.de}

\author{Julian Lenz}
\orcid{0000-0001-5250-0005}
\affiliation{\institution{Helmholtz-Zentrum Dresden-Rossendorf (HZDR) and Center for Advanced Systems Understanding (CASUS)}
  \city{G\"orlitz}
  \country{Germany}}
\email{j.lenz@hzdr.de}

\author{Nikhil Rao}
\orcid{0000-0003-2639-9892}
\affiliation{\institution{University of Delaware}
  \city{Newark}
  \state{DE}
  \country{USA}}
\email{nikhilr@udel.edu}

\author{Sunita Chandrasekaran}
\orcid{0000-0002-3560-9428}
\affiliation{\institution{University of Delaware}
  \city{Newark}
  \state{DE}
  \country{USA}}
\email{schandra@udel.edu}

\author{Richard Pausch}
\orcid{0000-0001-7990-9564}
\affiliation{\institution{Helmholtz-Zentrum Dresden-Rossendorf (HZDR)}
  \city{Dresden}
  \country{Germany}}
\email{r.pausch@hzdr.de}

\author{Michael Bussmann}
\orcid{0000-0002-8258-3881}
\affiliation{\institution{Helmholtz-Zentrum Dresden-Rossendorf (HZDR) and Center for Advanced Systems Understanding (CASUS)}
  \city{G\"orlitz}
  \country{Germany}}
\email{m.bussmann@hzdr.de}

\begin{abstract}
Autonomous agents driven by \glsentrylongpl{llm} increasingly do
research-adjacent tasks, and work best where a machine can check their work. Supercomputing is the next frontier: setting up a
software stack, tuning a simulation or applying a published method
are tasks that researchers defer because they cost time, not because they are
hard. Letting an agent do them, however, means
handing it an account on a shared machine. Today's harnesses run arbitrary
code and cannot prevent damage or exfiltration of
unrelated data. On a compute cluster, an agent with access to the scheduler inherits the user's
entire allocation without a rate limit. We present \textsc{Slurmtainer}, a
userland wrapper that keeps an agent in a container yet still lets it drive
\textsc{Slurm}: the agent submits, monitors and cancels
\emph{container-wrapped} jobs through a node-local server, while a per-client token bounds
access to both compute resources and data.
If the cluster allows jobs to submit further jobs (nested submission), the same
token---and therefore the same ceilings---applies to those nested jobs. The
jail---the container sandbox around the client---holds no live scheduler
credential, but the cluster's scheduler stays the authority. It runs without administrator privileges on
small clusters and leadership-class supercomputers like Frontier alike. We
demonstrate our implementation by having an agent deploy and run a distributed
simulation and in-transit model-training workflow.
\end{abstract}



\maketitle

\section{Introduction}
\label{sec:introduction}

Autonomous agents have become ubiquitous in frontier machine learning
research. They have taken over parts of mathematics where a proof checker
verifies the result~\cite{Feng_2026AutonomousMath,Alpoge_2026ZetaZeros,OpenAI_2026NavierStokes,Lei_2026FiniteTimeBlowup}, and are making similar strides
in software development~\cite{Jimenez_2024SweBench,Yang_2024SweAgent,Bui_2026TerminalCodingAgents}. The common ingredient is a cheap, objective
verifier---a proof assistant, a test suite or a compiler---and where one exists,
agents iterate for hours with sparse human
steering~\cite{Becker_2025MetrRct,Luo_2025CentaurEval}.

For \gls{hpc} users, the trial-and-error tasks agents are good at are
everywhere: bringing up a software stack, performance-tuning a simulation,
preparing inputs for a campaign, or re-applying code from a published study.
The verifier is also available, in a coarse form:
the job either produces the expected output or reports errors, and the numbers
either improve or not.

However, running an autonomous agent unconstrained is risky, and the risks of
agentic \gls{hpc} use have only recently been measured: agents on a shared cluster are a
small share of users but a disproportionate share of submissions, issue tens of
times more commands than humans and leak
credentials~\cite{Zheng_2026HpcAgents}. Three properties of today's harnesses
make this hard to contain. First, the harness executes whatever the agent generates, and
neither permission prompts nor approval gates are a security
boundary~\cite{Yang_2026ApprovalAbuse,Trong_2026SweMisbehavior,Earendil_2026Pi}.
Second, an agent with scheduler access can consume the full allocation. Nothing
inside a queue submission limits how fast or how much it asks for. Third,
because it runs with the user's full scope, it can read, modify or exfiltrate
any data the user can reach.

Containers solve the first problem for code run by an agent:
setting up an \textsc{Apptainer} jail~\cite{Kurtzer_2017Singularity,Apptainer_2026Docs} takes minutes and needs no administrator.
A more advanced local option, terok~\cite{Terok_2026}, adds default-deny control
of outbound network traffic (egress) and a host-side credential vault on top of
rootless podman.
These jails
do not scale to a cluster, because a job submitted to \textsc{Slurm}~\cite{Yoo_2003Slurm} leaves the container and executes on compute nodes with
the user's own identity. Jailing the agent therefore only helps if the agent's jobs
are jailed as well while the agent is still able to submit,
watch, and cancel its own jobs. Handing the agent the host's scheduler
binaries and credentials breaks the containment. Not handing them over makes the
agent useless for supercomputing.

In this paper we present how we expect agents to run safely on \gls{hpc} clusters
and our implementation of the principles we lay out: \textsc{Slurmtainer}.
Our main contributions are:
\begin{itemize}[leftmargin=1.2em,topsep=2pt,itemsep=1pt]
  \item A threat model and a design for safe agentic \gls{hpc} use in which the
   user delegates limited permissions to a \emph{client}, which
   may run agents or any code. Scheduler authority and file system access granted
   to it is an explicit budget which it
   carries everywhere it executes: in the initial jail and its compute jobs
   (Sec.~\ref{sec:architecture}).
  \item A set of requirements for the ways the client must be allowed to
   interact with the system to make agentic work effective
   (Sec.~\ref{sec:design}).
  \item \textsc{Slurmtainer}---An implementation which provides a
   \textsc{Slurm}-shaped, container-resident command surface
   which does not require a tool catalogue in the prompt and runs in userland, on
   any \textsc{Slurm} cluster which provides \textsc{Apptainer}.
\end{itemize}
We also show the agentic development and review process in which coding
agents built our implementation inside the stack it provides
(Sec.~\ref{sec:methods}); provide evaluations of a \textsc{Slurmtainer}-enabled
agent harness; and finally provide a full demonstration
by deploying on \gls{olcf} Frontier~\cite{Atchley_2023Frontier}, including
agent-driven container bring-up, a cross-node streaming workflow and a
distributed data-parallel scaling study (Sec.~\ref{sec:results}).

\section{Related Work}

\begin{table}[t]
\centering
\caption{Where related work bounds an agent or a client. Budget:
\emph{yes} enforces a scheduler budget, \emph{acc} only accounts for resources;
Tools: \emph{shell} = the client has a shell with arbitrary commands, \emph{cat} =
only a catalogue of actions, \emph{--} = no client action surface; FS:
\checkmark{} = the client can reach files with statically configured visibility,
$\times$ = it can reach all user files, \emph{--} = no arbitrary file
access; Act.: \checkmark{} = productive actions are checked against
allowed behaviour, not a resource cap;
Jail: \checkmark{} = the client runs in a jail; UL: \checkmark{} = needs no
administrator; $^{*}$: the work does not present \glspl{llm} as its use
case.}
\label{tab:related}
\setlength{\tabcolsep}{1.2pt}
\begin{tabular*}{\columnwidth}{@{\extracolsep{\fill}}p{2.7cm}ccccccp{1.95cm}@{}}
\toprule
Name & Bud. & Tools & FS & Act. & Jail & UL & Summary \\
\midrule
KBase Research Agent~\cite{GuptaRiehlCashmaChiviaNeelyCanonCottin_2026KbaseResearchAgentAutomateMultiAgentWorkflowConstruc} & -- & cat & -- & -- & -- & -- & app catalog \\
StructBio\-Reasoner~\cite{SinclaMeigooVasanGokdemLianMaBabuji_2026ScalableAgenticReasoninDesigninBiologicTargetinIntrinsiDisorder} & -- & cat & -- & -- & -- & -- & fixed tools \\
ChemGraph~\cite{Pham_2026ChemGraph} & -- & cat & -- & -- & \checkmark & \checkmark & Docker jail \\
\midrule
SAIA$^{*}$~\cite{Doosthosseini_2026Saia} & no & -- & -- & -- & -- & -- & confined cmds \\
EBDP~\cite{Akarma_2026Ebdp} & no & cat & -- & \checkmark & -- & \checkmark & one call \\
lara-hpc~\cite{Dawson_2026LaraHpc} & no & cat & -- & -- & -- & \checkmark & MCP tools \\
Diamond~\cite{Xie_2026DiamondAgent} & yes & cat & -- & -- & -- & \checkmark & credit budgets \\
Palmetto$^{*}$~\cite{Godfrey_2026PalmettoApi} & no & -- & -- & -- & -- & -- & API perms \\
RASER~\cite{AttarKhorasani_2026Raser} & no & shell & \checkmark & -- & -- & \checkmark & job arrays \\
Maple~\cite{Wu_2025Maple} & no & cat & -- & -- & -- & \checkmark & launcher cmds \\
Li 2026~\cite{Li_2026TrustedCredentials} & -- & -- & -- & -- & -- & -- & agenda \\
\midrule
ASCEND~\cite{Liu_2026Ascend} & yes & shell & $\times$ & -- & -- & \checkmark & node-hour cap \\
HPC Navigator~\cite{Haan_2026HpcNavigator} & yes & shell & $\times$ & -- & -- & \checkmark & cost approval \\
Enclawed~\cite{Metere_2026Enclawed} & acc & shell & $\times$ & -- & -- & -- & ledger \\
\midrule
FirecREST, S3M, OOD$^{*}$~\cite{Cruz_2020FirecREST,Hudak_2018OpenOnDemand,Palme_2025FirecRESTv2,Skluzacek_2025S3M} & acc & -- & -- & -- & -- & -- & site REST \\
\midrule
AEGIS~\cite{Li_2026Aegis} & no & shell & $\times$ & \checkmark & -- & -- & syscall checks \\
ZT-OpenClaw~\cite{Chen_2026ZtOpenClaw} & no & shell & \checkmark & -- & -- & -- & tenant labels \\
CapScope~\cite{Bouras_2026CapScope} & no & cat & \checkmark & -- & -- & \checkmark & tool caps \\
AgentCap~\cite{Suresh_2026AgentCap} & no & cat & $\rightarrow$ & \checkmark & -- & \checkmark & call budgets \\
\midrule
agent-sandbox~\cite{Katosh_2026AgentSandbox} & no & shell & \checkmark & -- & \checkmark & \checkmark & jail, wrapped \\
\midrule
\textbf{\textsc{Slurmtainer}} & yes & shell & \checkmark & -- & \checkmark & \checkmark & carried budget \\
\end{tabular*}
\end{table}

\label{sec:related}

\textbf{Agents and their harnesses.} The agentic loop of reasoning, acting and
observing~\cite{Yao_2023ReAct} is now packaged in general harnesses that edit
files, run commands and use tools~\cite{OpenCode_2026Docs,Anthropic_2026ClaudeCode,OpenAI_2026Codex,Earendil_2026Pi}. They execute arbitrary code with the user's
rights, and approval prompts are a usability feature, not an isolation
mechanism~\cite{Yang_2026ApprovalAbuse,Trong_2026SweMisbehavior}. Multi-agent and science agents raise autonomy without changing that
premise~\cite{Wu_2023AutoGen,Hong_2024MetaGpt,LangChain_2024LangGraph,Boiko_2023Coscientist,Lu_2024AiScientist,Bran_2024ChemCrow}.

\textbf{Agents on \gls{hpc} systems.} In advanced scientific computing, agentic
work is now prominent. For example, KBase
Research
Agent~\cite{GuptaRiehlCashmaChiviaNeelyCanonCottin_2026KbaseResearchAgentAutomateMultiAgentWorkflowConstruc}
and StructBioReasoner~\cite{SinclaMeigooVasanGokdemLianMaBabuji_2026ScalableAgenticReasoninDesigninBiologicTargetinIntrinsiDisorder}
run multi-agent workflows on \gls{hpc} capacity: the first through a
platform-native engine, the second through Academy~\cite{Kamatar_2025Academy},
an agentic layer that runs on Parsl~\cite{Babuji_2019Parsl} and submits to
remote endpoints through Globus~\cite{Allen_2012Globus}. HiPerRAG~\cite{GokdemSiebenBraceWellsHsuHippeSetty_2025HiperragHighPerformaRetrievaAugmenteGeneratiScientifInsights}
scales stages driven by a model \gls{api} with Parsl; CelloAI~\cite{AtifChopraKilicWangDongLeggetLin_2026CelloaiLeveragiLargeLanguageModelsHpcSoftwareDevelopm}
assists software development, CodeScribe~\cite{DhruvDubey_2025LeveragiLargeLanguageModelsCodeTranslatSoftwareDevelopm}
translates code. VibeCodeHPC, El Agente and
ChemGraph~\cite{Hayashi_2026VibeCodeHpc,Zou_2025ElAgente,Pham_2026ChemGraph} let
agents drive simulations. A survey of \gls{llm} use on
supercomputers~\cite{Ljaljevic_2026LlmHpcSurvey} and a recent measurement
study~\cite{Zheng_2026HpcAgents} describe the payoff and the risks we address
here. All of these need execution capacity, and none scopes the client's
scheduler authority or jails its payload. In the following we survey recently
published approaches to give agents access to \gls{hpc}, with varying degrees
of containment. We group the approaches by what they bound: the shape of the
client's requests, the amount of work it may request, the actions it takes, and
whether its code runs in a jail. The surveyed works are also listed in
Table~\ref{tab:related}.

Some of the specialized systems mentioned above can also be categorized as
\textbf{constrained interfaces}, which focus on bounding the shape of the
request, not necessarily the amount of requests: the agent may call only
predefined tools, permitted \gls{api} operations or is granted single-use
permits, so the agent cannot issue an unconstrained, free-form request---one
whose shape is not fixed by a tool or \gls{api} schema. Very recent preprints
describe various approaches for constrained interfaces through which more
general agents can access \gls{hpc} systems, focussing on different access
paths.
SAIA~\cite{Doosthosseini_2026Saia} admits only commands
confined by \gls{ssh}, EBDP~\cite{Akarma_2026Ebdp} binds a permit to
the digest of one canonical call, and lara-hpc~\cite{Dawson_2026LaraHpc}
exposes fixed \gls{mcp} signatures on Fugaku. Diamond
Agent~\cite{Xie_2026DiamondAgent} exposes typed skills for cross-site resource
discovery, data movement, submission and retrieval, authorizing each against
resource, walltime and site-credit budgets. The rest constrain only part of
the path: the Palmetto API~\cite{Godfrey_2026PalmettoApi} guards
\texttt{slurmrestd} with per-operation permissions,
RASER~\cite{AttarKhorasani_2026Raser} and Maple~\cite{Wu_2025Maple} bound where
the work runs rather than what may be submitted,
and a position pre-print~\cite{Li_2026TrustedCredentials} argues for task-scoped
authority without an implementation.

Other approaches provide scheduler \textbf{budgets without a jail}.
These systems bound what an agent may request
at an enforcement point outside the running harness: a site account (an
account at an HPC centre), a broker in the request path, a portal or a
host-side ledger. ASCEND and HPC
Navigator~\cite{Liu_2026Ascend,Haan_2026HpcNavigator} check each request
against a threshold and hand the expensive ones to a human, with the latter
conceding that a shell can act around the approval.
Enclawed~\cite{Metere_2026Enclawed} bounds more than one request: it gates the exec path against caps and a lifetime node-hour budget,
comes closest to accounting, and its agent runs in a gateway holding the
operator's credentials. Site
portals---Open OnDemand, FirecREST and
S3M~\cite{Hudak_2018OpenOnDemand,Cruz_2020FirecREST,Palme_2025FirecRESTv2,Skluzacek_2025S3M}---likewise
authorize each request against an access relationship or an allocation, but
because they serve many users, they need a site installation and an operator.
Notably, an agent with access to interfaces of this type can execute arbitrary
code on the target system outside a jail, leaving the user's data and
permissions on the system exposed.

A proposed way to actually contain agents is to enforce \textbf{policy at the
action level}, ideally for both the agent and its jobs.
AEGIS~\cite{Li_2026Aegis} checks syscalls against task-derived behavioural
constraints, ZT-OpenClaw-HPC~\cite{Chen_2026ZtOpenClaw} adds a site-level
per-action decision point, CapScope~\cite{Bouras_2026CapScope} scopes tool
authority against prompt injection, and AgentCap~\cite{Suresh_2026AgentCap}
evaluates intent, trust and argument provenance at every tool call with
budget-bounded tokens. In our view, these approaches come with complex trade-offs
at best: make the policy too tight and the agent becomes useless, too loose and
the containment breaks; there may not be much fertile middle ground.

Our category of interest is \textbf{brokers for letting jailed code drive a
scheduler}: run the client---the agent and all the code it runs anywhere---in
the same jail and give it free rein inside. The bound is its interaction with
the outside: how it controls jobs, shapes its execution environment or accesses
other restricted resources. We found one notable implementation in
agent-sandbox~\cite{Katosh_2026AgentSandbox}, whose \emph{Chaperon}
proxy keeps the ``munge'' socket~\cite{Munge_2024Munge} and the \textsc{Slurm} binaries out of a
bubblewrap~\cite{Containers_2026Bubblewrap} or
firejail~\cite{Netblue30_2026Firejail} sandbox, leaving the client a shell but
no scheduler credential. Its wrapped commands and flag allow-lists put no
ceiling on what the client may request, and the proxy scopes the queue and
cancellation to its own jobs while accounting stays at user scope. Still, it
remains the closest to what we propose here.

\textbf{Interface cost.} Exposing the scheduler as \gls{mcp}
tools~\cite{Anthropic_2024Mcp,Mcp_2025Spec} is fashionable, but schemas occupy a
growing part of the context window~\cite{Sakizli_2026ToolSchemaCompression},
while \gls{mcp} helps with governance~\cite{Malik_2026McpVsCli}. Agents know the
\gls{cli} from pre-training, and policy belongs in the broker, not the schema.

Across these approaches, no published system we found makes a
batch-scheduler resource budget \emph{a property of the credential the jailed
client presents} and carries it into nested job submission while maintaining
jailed execution of all payloads.

\section{\textsc{Slurmtainer}: Design and Implementation}
\label{sec:design}

The related work leaves three gaps for an autonomous client on a shared
cluster: a user cannot delegate cluster resources to code and have the bound
travel with it (Sec.~\ref{sec:token}); cannot give that code a filesystem view
that follows everything it submits (Sec.~\ref{sec:container}); and cannot let it
control its execution environment within configured constraints
(Sec.~\ref{sec:image}). We use the term \emph{client} for the payload we want to
contain: an agent, the code an agent runs, or any other software a user may put
into a jail. The user delegates to it by handing it a token that grants a
defined set of permissions. A client is in general distributed: it executes in
many jails, across any number of nodes, under the same token. An HPC site
could close the gaps by letting users declare sub-users and delegate parts of
their permissions; \textsc{Slurmtainer} is a portable userland implementation of
that idea today, independent of the site.

\subsection{Threat model and architecture}
\label{sec:architecture}

We assume an agent that executes model-generated code with the user's rights
inside a container image, and a site on which the user has no administrator
privilege. Anything an agent executes has the agent's trust level and therefore
runs as the same client. Anything that can steer the agent---issue text,
repository content, tool output---is treated as untrusted.

To keep the agent effective within this model, we propose a system where it runs
as a \emph{client} with delegated authority. The user can hand a client their
cluster identity without
handing it the machine: the client does real work through the scheduler while
the user bounds what it may consume and see and where its code may run. The
client must be contained everywhere it executes, so the client's cooperation
is not required.
This design
prevents: (i) damage or exfiltration of data outside explicitly specified
file-system locations, (ii) unbounded consumption of the user's allocation,
(iii) interference with the user's or other clients' jobs, and (iv) silent
escape of the payload from the container onto compute nodes.

\begin{figure}[t]
  \centering
  \providecolor{stblue}{RGB}{70,130,180}
\providecolor{storange}{RGB}{170,92,30}
\tikzset{
  arch-zone/.style={draw=black!45, fill=white, rounded corners=4pt,
    line width=0.4pt},
  arch-box/.style={draw=black!85, fill=white, rounded corners=2.5pt,
    line width=0.4pt, align=left, font=\scriptsize, inner sep=2.5pt},
  arch-jail/.style={arch-box, draw=black, line width=1pt, fill=white},
  arch-ctl/.style={arch-box, draw=stblue!60!black, fill=stblue!10},
  arch-shared/.style={arch-box, fill=black!7, draw=black!55},
  arch-net/.style={arch-box, draw=storange!85!black, fill=storange!9},
  arch-title/.style={font=\footnotesize\itshape, text=black!65,
    fill=white, inner sep=1.5pt},
  arch-tag/.style={font=\scriptsize\bfseries, text=black, fill=white,
    inner xsep=1pt, inner ysep=0pt},
arch-flow/.style={-{Stealth[length=3pt,width=2.4pt]}, line width=1pt,
    draw=black!85},
  arch-req/.style={arch-flow, draw=stblue},
  arch-fs/.style={{Stealth[length=3pt,width=2.4pt]}-{Stealth[length=3pt,width=2.4pt]},
    line width=0.45pt, draw=black!60},
  arch-cred/.style={-{Stealth[length=2.5pt,width=2pt]}, line width=0.4pt,
    draw=storange!85!black, dash pattern=on 1pt off 1.5pt},
  arch-note/.style={font=\scriptsize, align=left, inner sep=1pt,
    text=black!85},
}
\begin{tikzpicture}[x=1pt,y=1pt,baseline=(current bounding box.south)]
\node[arch-jail, text width=70pt] (agent) at (-67.5,-31) {{\itshape client container}\\
    LLM agent + tools\\
    shims: \texttt{sbatch}, \texttt{srun},\\
    \texttt{squeue}, \texttt{scancel}, \dots\\
    token, sockets (ro)};
  \node[arch-ctl, text width=88pt] (srv) at (65.5,-31) {{\itshape \textsc{Slurmtainer} server}\\
    private munge key\\
    peer uid + token check\\
    budget: nodes, time, rate\\
    host \textsc{Slurm} CLI};
  \node[arch-net, text width=70pt] (lproxy) at (-67.5,-72) {{\itshape credential proxy}\\
    secrets stay on host};

\node[arch-shared, text width=50pt] (ctld) at (-77.5,-115.5) {{\itshape \textsc{Slurm} controller}};
  \node[arch-shared, text width=60pt] (fs) at (79.5,-115.5) {{\itshape shared file system}\\
    job descriptors,\\
    job scripts;\\
    atomic writes};

\node[arch-jail, text width=70pt] (job) at (-67.5,-171) {{\itshape payload container}\\
    agent or application\\
    started with \textsc{Apptainer}\\
    command shims\\
    token, sockets (ro)};
  \node[arch-ctl, text width=88pt] (side) at (65.5,-171) {{\itshape \textsc{Slurmtainer} sidecar}\\
    private munge key\\
    peer uid + token check\\
    budget: nodes, time, rate\\
    host \textsc{Slurm} CLI};
  \node[arch-net, text width=70pt] (proxy) at (-67.5,-212) {{\itshape credential proxy}\\
    secrets stay on host};

\begin{scope}[on background layer]
    \node[arch-zone, fit=(agent)(srv)(lproxy), inner xsep=5pt, inner ysep=8pt] (lzone) {};
    \node[arch-zone, fit=(job)(side)(proxy), inner xsep=5pt, inner ysep=8pt] (czone) {};
  \end{scope}
  \node[arch-title, anchor=east] at ([xshift=-6pt,yshift=2pt]lzone.north east)
    {client host (login or compute node)};
  \node[arch-title, anchor=east] at ([xshift=-6pt]czone.south east)
    {batch host of a submitted job};

\node[arch-tag, anchor=west] at ([xshift=4pt,yshift=1.5pt]agent.north west) {jail};
  \node[arch-tag, anchor=west] at ([xshift=4pt,yshift=1.5pt]job.north west) {jail};

\draw[arch-req] (agent.east) --
    node[arch-note, above=1.5pt] {private socket} (srv.west);
  \draw[arch-req] (job.east) --
    node[arch-note, above=1.5pt] {private socket} (side.west);

\draw[arch-flow] (srv.south -| 26,0) |- ([yshift=3.5pt]ctld.east);
  \draw[arch-flow] (side.north -| 38,0) |- ([yshift=-3.5pt]ctld.east);
  \node[arch-note, anchor=south] at ($(ctld.east)+(38,4.5)$) {submits job};
  \node[arch-note, anchor=north] at ($(ctld.east)+(44,-4.5)$) {job steps / follow-up jobs};
  \draw[arch-fs] (srv.south -| fs.north) -- (fs.north);
  \draw[arch-fs] (side.north -| fs.south) -- (fs.south);
\draw[arch-flow] (ctld.south) -- ([yshift=1.5pt]ctld.south |- czone.north);
  \node[arch-note, anchor=west] at ([xshift=2pt]$(ctld.south)!0.5!(ctld.south |- czone.north)$)
    {starts job};

\draw[arch-cred] (agent.south) -- (lproxy.north);
  \draw[arch-cred] (job.south) -- (proxy.north);
  \node[arch-box, draw=storange!85!black, text width=70pt] (svc) at (-67.5,-247)
    {authenticated services:\\LLM API, GitLab};
  \draw[arch-cred] (lproxy.west) -- (-115,-72) |- (svc.west);
  \draw[arch-cred, -] (proxy.west) -- (-115,-212);

\foreach \n in {agent,job} {
    \fill[stblue] ([xshift=-2pt,yshift=-2pt]\n.east) rectangle +(4pt,4pt);
    \fill[storange!85!black] ([xshift=-2pt,yshift=-2pt]\n.south) rectangle +(4pt,4pt);
  }
\end{tikzpicture}
   \caption{Architecture and request path. The client container holds only the
  command shims, a read-only token file and a read-only bind of the server's
  socket directory. The server authenticates the peer, checks the
  token and its budget, and invokes the real scheduler. Jobs run one payload
  container on the batch host beside a sidecar---a sibling process, not a
  process inside the jail---that serves further requests there.
  \Description{Block diagram of the client container, the server
  and the batch-host sidecar, with the request path from a command shim through
  the authenticated socket to the real scheduler.}}
  \label{fig:architecture}
\end{figure}
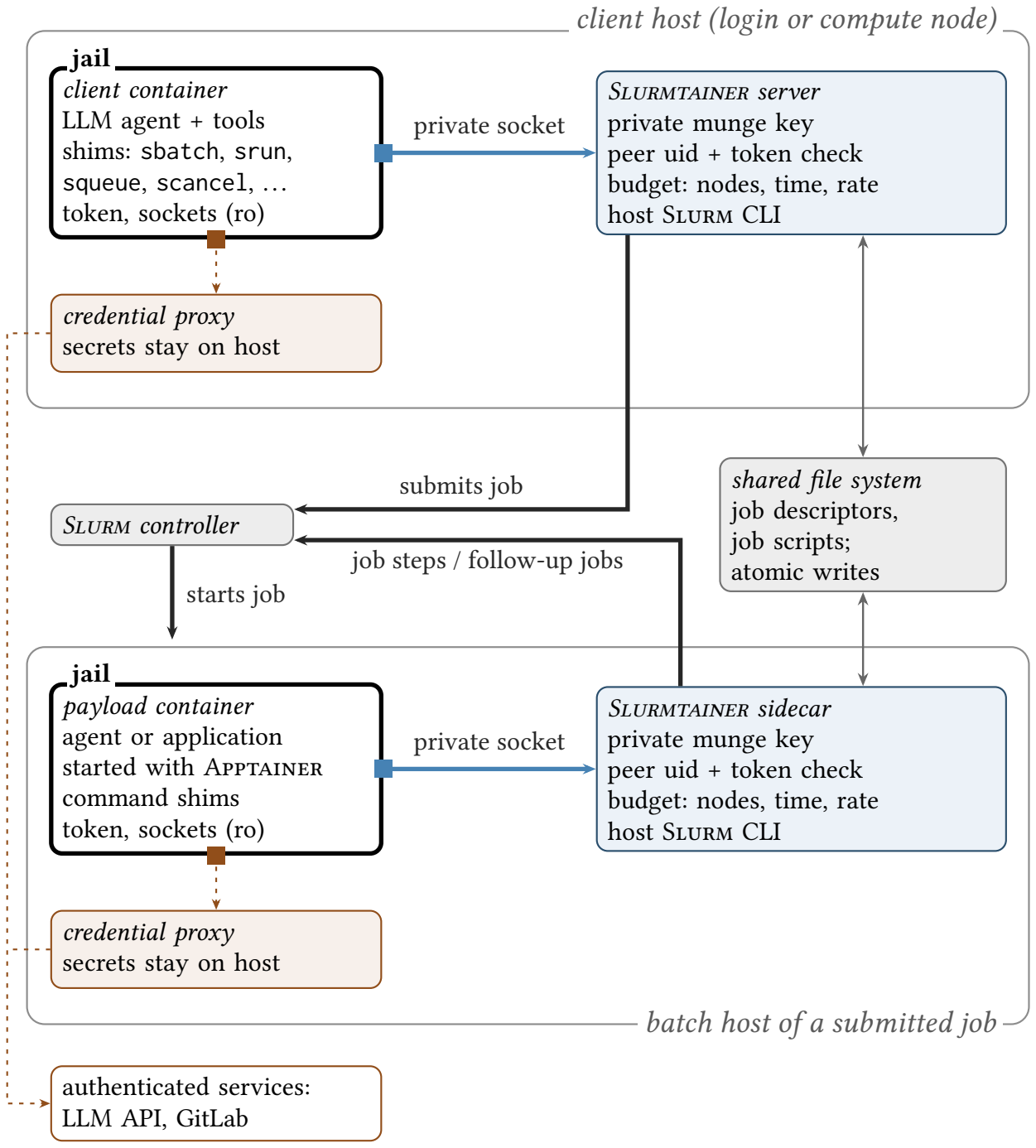

Figure~\ref{fig:architecture} shows the components of our implementation: a
single C++ binary takes all roles. We call a running node-local server an
\emph{instance}. An instance that a batch job starts beside its container is a
\emph{sidecar}. Both may provide the client with the same access.
The same binary is installed as a \emph{command shim} into the
container image under the \textsc{Slurm} command names.

The instance holds a private directory for sockets used to communicate with
clients. It must ensure that only the user ID nominally in control of a client
can send commands in its name. This can be done by simply restricting
file-system access to the sockets to the owning user or by checking the
\textsc{unix} socket option \texttt{SO\_PEERCRED} to identify the sender of
requests, which in principle allows a single instance to service clients of
multiple users. Our implementation enforces both and is currently restricted to
servicing only the owning user's clients. Additionally, the instance
authenticates a client's requests against a shared secret (a \emph{token}), so a
client is bound to the permissions and limits configured for its token
(Sec.~\ref{sec:token}).
The only state shared between nodes is a directory of job descriptors on a
shared file system, where each file is written atomically, so a reader never
sees a partial descriptor.

The instance is the broker: it translates authorized \textsc{Slurm}-shim
commands and executes the corresponding \textsc{Slurm} \gls{cli} commands and
other host operations (building and managing \textsc{Apptainer} images) on
behalf of the client.
The \textsc{Slurm} shim validates options, normalises resources, wraps the
request, including the client's token, and sends it to the server socket.

The attackable security surface exposed to the client, apart from \textsc{Apptainer} and
the Linux kernel, is the socket interface of the server instance. The shim
itself holds no authority: a compromised client can easily bypass it and attack
the server via the socket directly, while still showing its valid token. Hence,
the code implementing the server's socket interface must validate all input and
reject invalid input by default (fail closed). \textsc{Slurmtainer} includes
a fuzzing suite to test this surface.

\subsection{A scheduler-shaped interface}
\label{sec:broker}

On the productive side, an agent should be able to use an \gls{hpc} system
from inside the jail as if there were none, as far as possible. Furthermore,
as \textsc{Slurm} is currently the most commonly used scheduler, all major
\glspl{llm} have been trained on data showing how to use it---a bespoke
interface, e.g.\ through \gls{mcp}, would therefore leave intrinsic model
capability unused. Hence, we propose an interface which looks and behaves like
\textsc{Slurm}, at least for most common use-cases and where \textsc{Slurm}'s
features are allowable in an agentic context.

This makes economic use of the limited context (no manual or skill is needed),
and existing job scripts run inside the jail unmodified, which matters for human
review of agent-written workflows.

\textsc{Slurmtainer} already supports a large part of \textsc{Slurm}'s
commands and their options: \texttt{sbatch}, \texttt{salloc}, \texttt{srun},
\texttt{sbcast}, \texttt{squeue}, \texttt{sinfo}, \texttt{scontrol},
\texttt{sacct}, \texttt{sstat} and \texttt{scancel}, with over 150 long options
in one policy table. Commands and options exclusive to cluster administrators
are out of scope. How a supported option is treated, and which limits apply,
are defined by the token the client presents (Sec.~\ref{sec:token}).

An accepted job or job step is rendered into a script whose payload is
\texttt{apptainer exec} of the client image with the token's file system binds,
which is then submitted (\texttt{sbatch}) or run (\texttt{srun}), respectively.
What \textsc{Slurm} actually executes is a container (potentially with a
sidecar), even though the client never wrote a container command.

\subsection{Token-scoped scheduler authority}
\label{sec:token}

For the user to delegate bounded access to both their scheduler and file-system
authority, we propose a \emph{token} that the client carries and uses to
authenticate with the broker. This token can be passed into all jobs the client
submits or stay with the initial client session. As an extension, attenuated
tokens could be passed to the client's jobs, with the scope decided by the
agent, to hierarchically limit the blast radius of rogue sub-agents or of bugs in executed
job scripts~\cite{Birgisson_2014Macaroons,Withers_2018SciTokens}. The applied
bounds must be explicit and readable by the operator, and the client can request
resources or file-system access within them.

\textsc{Slurmtainer} implements this, currently without token attenuation. A
token binds a client identity to a work home (a per-token directory for the
client's files), additional file-system binds (Sec.~\ref{sec:container}), a
(default) image (Sec.~\ref{sec:image}), and a set of scheduler resources. It
also binds the identity to its queue scope: an agent can terminate while its
compute jobs are queued or running and view \emph{its own} queue on its next
turn. Table~\ref{tab:token} summarizes the
available dimensions. In the following we discuss the scheduler scope; the other
aspects are discussed in dedicated sections.

A token carries a list of allowed partitions, accounts and \gls{qos} values, and
a budget (Table~\ref{tab:token}). The budget has per-job ceilings as well as caps
on queued, running and total jobs, and a sliding one-minute window submission
rate limit enforced per instance.

All options which control the size of resource allocations
(e.g.\ \glspl{cpu}, memory, partitions) are interpreted by the server and
accepted or rejected based on the configured limits; only allowed
configurations are passed to \textsc{Slurm}. Options which only control job
behaviour inside an allocation (e.g.\ pinning, job name) are sanitized and
forwarded. Everything is based on allow lists: any option unknown to the
implementation is rejected by name, so a client cannot smuggle an unconsidered
option, and a refused agent learns which limitation it hit.

\textsc{Slurm} commands which query or modify job and queue state
(\texttt{squeue}, \texttt{scontrol}, \texttt{sacct}, \texttt{sstat} and
\texttt{scancel}) are scoped to the jobs the client submitted, so it can only
see and affect its own jobs; a foreign job id answers like an unknown one, and a
dependency may only reference the token's own live jobs, so a client can chain
its own work without attaching to a foreign job.

For a user who runs agents, these caps are guardrails and an accounting
mechanism: the broker makes the client's behaviour bounded and attributable.

\begin{table}[t]
  \centering
  \footnotesize
  \caption{What a token bounds, by concern. Each row names the enforcement
  mechanism and the type of limit; ceilings bound a single request and are never
  injected as job defaults, and the site's hard limits stay with \textsc{Slurm}.}
  \label{tab:token}
  \begin{tabular}{@{}>{\raggedright\arraybackslash}p{0.33\columnwidth}
      >{\raggedright\arraybackslash}p{0.60\columnwidth}@{}}
    \toprule
    Dimension & Enforcement and limit type \\
    \midrule
    \multicolumn{2}{@{}l}{\itshape Scheduler}\\
    partitions, accounts, \gls{qos} & allow-list: token defaults \\
    per-job ceilings & ceilings: larger requests are refused \\
    job counts, submission rate & admission counters and a sliding-window rate limit \\
    queries: queue, accounting, show & scope: only the token's own jobs \\
    job control: cancel, update, requeue & scope: only the token's own jobs \\
    \texttt{sinfo} & allow-list: only the token's partitions \\
    dependencies, nested submission & scope check: nested submission is a switch \\
    \midrule
    \multicolumn{2}{@{}l}{\itshape File system}\\
    work home & writable envelope at a per-token target, optionally \mbox{read-only} \\
    extra binds & allow-listed: read-only or read-write, global or per partition \\
    broadcast & allow-list: narrows sources and destinations \\
    \midrule
    \multicolumn{2}{@{}l}{\itshape Image library}\\
    image selection and build & allow-list: build is a switch \\
    cache quotas & hard count and byte ceilings, soft byte budget, build-\mbox{walltime} ceiling \\
    \bottomrule
  \end{tabular}
\end{table}

\subsection{Job deployment and containment}
\label{sec:container}

Apart from scheduler access, all actions of the client must be contained
within a pre-defined envelope. We propose to use the existing capabilities of
container runtimes such as \textsc{Apptainer} to provide granular control: which data the
client can \emph{see}, and is thus at risk of exfiltration; which file-system
locations it can write, and so which data can be modified. The client---the
agent and all code it chooses to execute---must not leave the jail on a compute
node and must see only the host paths the user chose, at the same paths wherever
it runs.

\textsc{Slurmtainer} runs a job script as one payload container, which binds the
work home and additional read-only and read-write binds. Binds can be configured
per partition, to attach node-local file systems such as SSD burst buffers, or
devices that are not available on all nodes.

The job script runs only on the \emph{job host}; it is not a \textsc{Slurm} job
step. Multi-node work uses steps via \texttt{srun} (Sec.~\ref{sec:steps}), each
a new container of the same job. The isolation profile is per token: a full
profile renders \texttt{-{}-containall} (\texttt{-{}-contain -{}-pid} for steps),
with a private \texttt{/tmp} and \texttt{/dev/shm}, while a shared profile still
renders \texttt{-{}-contain}, because without it the site's automatic binds
override the work-home bind and the jail leaks the real home. A token can
instead give the job one node-local \texttt{/dev/shm} that all its containers
share. Where \textsc{Slurm} accesses the file system on the submitter's behalf,
the paths passed to \textsc{Slurm} are validated against the locations the
client may read or write; this includes \textsc{Slurm}'s standard output and
error files.

The sidecar runs for every job on its batch host and serves the job container's
scheduler commands: steps, queries, control and broadcast. Step containers
are launched without a sidecar and thus cannot interact with the scheduler.
Nested submission is a separate switch: with it enabled the job may also submit
jobs with the token it holds; with it disabled \texttt{sbatch} and
\texttt{salloc} are refused, while the rest keeps working.

\subsection{Allocations, steps and file broadcast}
\label{sec:steps}

Beyond one batch job, interactive work must get the same treatment: reserve
capacity, start differently shaped steps inside it, and place a file on every
node of the allocation, without a second interface or an escape from the jail.

\textsc{Slurmtainer} translates \texttt{salloc} into an asynchronous call to the
host \texttt{salloc -{}-no-shell}, polls until the allocation runs and prints the
bare job id. The allocation lives until it is cancelled or reaches its walltime
limit. Steps are created with \texttt{srun -{}-jobid}, are capped by the
allocation's per-task cores, inherit no environment unless variables are named
with \texttt{-{}-export}, and are refused when their working directory leaves
the work home.

\textsc{Slurmtainer} does not support the \texttt{-{}-pty} option of
\texttt{srun}. For one, most common harnesses do not let the agent drive an interactive
terminal, but run its commands separately and capture the output. The main reason,
however, is complexity and security: forwarding a \gls{pty} into a job
container is intricate for little payoff, and it adds an attack surface. The
broker would start the container under a shell on the host and forward that
shell to the client; if the client can make the container exit without the
broker noticing, the other end of the forwarded terminal is a host shell.

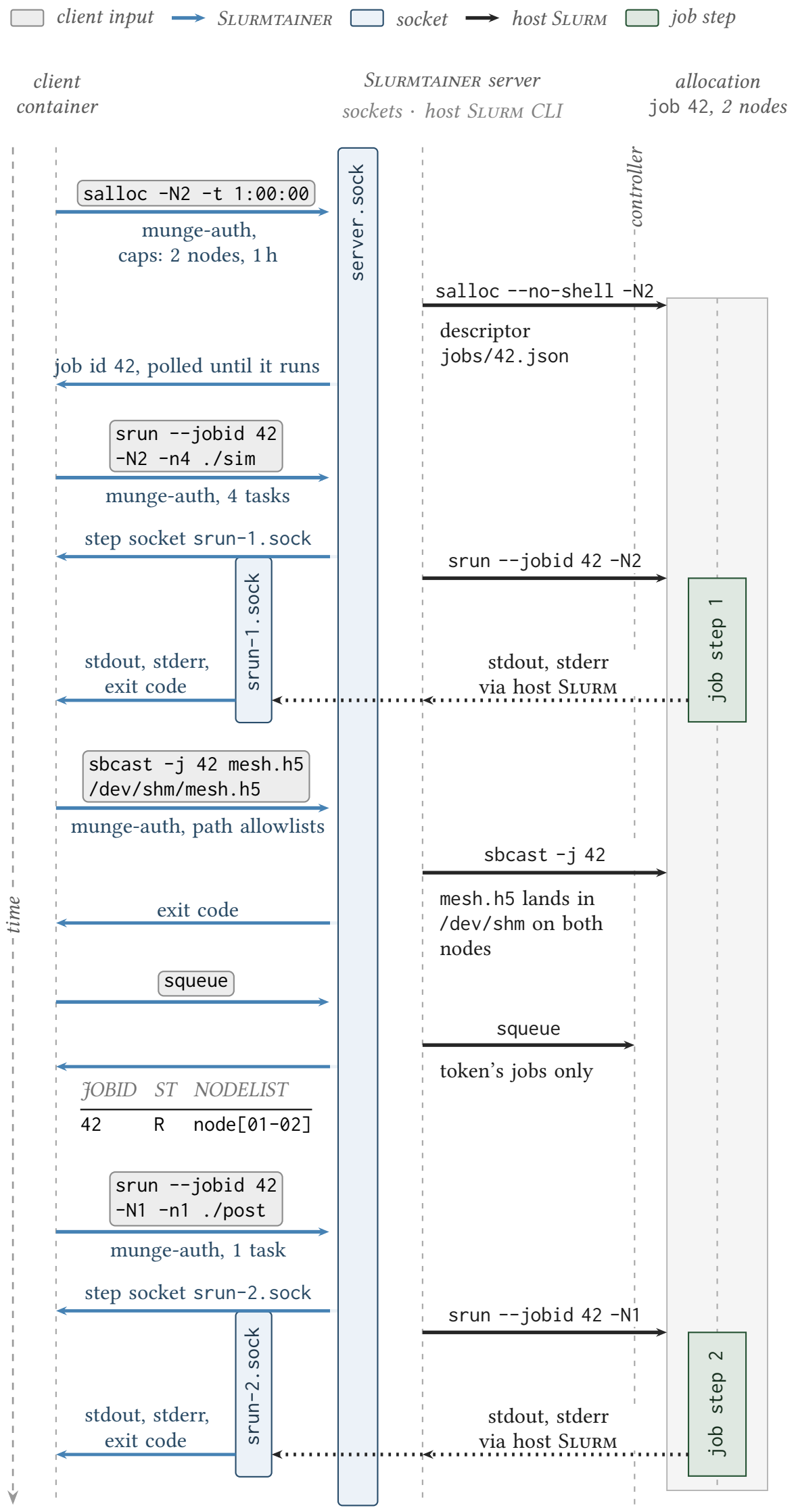
\begin{figure}[t]
  \centering
  \providecolor{stblue}{RGB}{70,130,180}
\providecolor{stgreen}{RGB}{52,112,70}
\tikzset{
  seq-head/.style={font=\scriptsize\itshape, text=black!65, align=center,
    inner sep=1pt},
  seq-life/.style={draw=black!35, line width=0.4pt,
    dash pattern=on 1.5pt off 2pt},
seq-req/.style={-{Stealth[length=3pt,width=2.4pt]}, line width=1pt,
    draw=stblue},
  seq-rep/.style={-{Stealth[length=3pt,width=2.4pt]}, line width=0.9pt,
    draw=stblue},
  seq-cli/.style={-{Stealth[length=3pt,width=2.4pt]}, line width=1pt,
    draw=black!85},
  seq-out/.style={seq-cli, dash pattern=on 0.7pt off 1.5pt},
  seq-cmd/.style={draw=black!45, fill=black!7, rounded corners=1.5pt,
    inner sep=1.5pt, font=\scriptsize\ttfamily, align=left},
  seq-wire/.style={font=\scriptsize, text=stblue!55!black, align=center,
    inner sep=0.6pt},
seq-act/.style={font=\scriptsize, text=black!90, align=center,
    inner sep=0.6pt, fill=white},
  seq-note/.style={font=\scriptsize, text=black!90, align=left,
    inner sep=0.6pt},
  seq-sock/.style={draw=stblue!60!black, fill=stblue!10,
    line width=0.4pt, rounded corners=1.2pt},
  seq-socklab/.style={font=\scriptsize\ttfamily, text=stblue!40!black,
    inner sep=0.3pt},
seq-alloc/.style={draw=black!30, fill=black!22, fill opacity=0.18,
    line width=0.35pt},
  seq-step/.style={draw=stgreen!75!black, fill=stgreen!16,
    line width=0.4pt},
  seq-axis/.style={-{Stealth[length=4pt,width=3pt]}, draw=black!40,
    line width=0.5pt, dash pattern=on 2pt off 2pt},
  seq-kbox/.style={minimum width=9pt, minimum height=4.5pt, inner sep=0pt,
    rounded corners=0.6pt, line width=0.4pt},
  seq-kcmd/.style={seq-kbox, draw=black!45, fill=black!7},
  seq-ksock/.style={seq-kbox, draw=stblue!60!black, fill=stblue!10},
  seq-kstep/.style={seq-kbox, draw=stgreen!75!black, fill=stgreen!16},
  seq-karr/.style={minimum width=9pt, minimum height=0pt, inner sep=0pt},
  seq-bypass/.style={draw=none, fill=white, fill opacity=0.9},
seq-lab/.style={above=\seqLabGap},
  seq-cmdlab/.style={above=\seqCmdGap},
  seq-wirelab/.style={below=\seqWireGap},
}
\begingroup\hyphenpenalty=10000 \exhyphenpenalty=10000
\begin{tikzpicture}[x=1pt,y=1pt,baseline=(current bounding box.south)]
\def\seqLabGap{1pt}     \def\seqCmdGap{1.5pt}   \def\seqWireGap{2pt}    \def\seqGapMsg{26pt}    \def\seqGapSock{22pt}   \def\seqGapHost{6pt}    \def\seqGapOut{34pt}    \def\seqStepHalf{8pt}   \def\seqStepHt{40pt}    \def\seqSockHalf{5pt}   \def\seqSockHt{46pt}    

\coordinate (col-axis)     at (-112,0);   \coordinate (col-cli)      at (-100,0);   \coordinate (col-req)      at (-24,0);    \coordinate (col-sock-w)   at (-21.5,0);  \coordinate (col-sock-c)   at (-16,0);    \coordinate (col-sock1)    at (-45,0);    \coordinate (col-sock2)    at (-45,0);    \coordinate (col-cmd)      at (-61,0);    \coordinate (col-wire)     at (-60.5,0);  \coordinate (col-wire-rep) at (-63.5,0);  \coordinate (col-note)     at (6,0);      \coordinate (col-srv)      at (2,0);      \coordinate (col-srv-hdr)  at (10,0);     \coordinate (col-outlab)   at (37,0);     \coordinate (col-ctrl)     at (61,0);     \coordinate (col-squeue)   at (61,0);     \coordinate (col-alloc-w)  at (70,0);     \coordinate (col-job)      at (84,0);     \coordinate (col-alloc-e)  at (98,0);     \coordinate (col-legend)   at (-108,0);   

\coordinate (row-legend)    at (0,12);
  \coordinate[below=14pt of row-legend]    (row-head);     \coordinate[below=22pt of row-head]      (row-life-top); \coordinate[below=18pt of row-life-top]  (row-salloc);   \coordinate[below=26pt of row-salloc]    (row-salloc-host); \coordinate[below=22pt of row-salloc-host] (row-salloc-rep);
  \coordinate[below=\seqGapMsg of row-salloc-rep]  (row-srun1); \coordinate[below=\seqGapSock of row-srun1]      (row-srun1-sock);
  \coordinate[below=\seqGapHost of row-srun1-sock] (row-srun1-host);
  \coordinate[below=\seqGapOut of row-srun1-host]  (row-srun1-out);
  \coordinate[below=30pt of row-srun1-out]  (row-sbcast);  \coordinate[below=18pt of row-sbcast]            (row-sbcast-host);
  \coordinate[below=14pt of row-sbcast-host]       (row-sbcast-rep);
  \coordinate[below=22pt of row-sbcast-rep]        (row-squeue); \coordinate[below=12pt of row-squeue]            (row-squeue-host);
  \coordinate[below=\seqGapHost of row-squeue-host] (row-squeue-rep);
  \coordinate[below=46pt of row-squeue-rep]  (row-srun2);   \coordinate[below=\seqGapSock of row-srun2]      (row-srun2-sock);
  \coordinate[below=\seqGapHost of row-srun2-sock] (row-srun2-host);
  \coordinate[below=\seqGapOut of row-srun2-host]  (row-srun2-out);
  \coordinate[below=14pt of row-srun2-out]   (tl-end);      

\node[seq-kcmd] (lg-key-client) at (col-legend |- row-legend) {};
  \node[seq-head, right=2pt of lg-key-client] (lg-lab-client) {client input};
  \node[seq-karr, right=4pt of lg-lab-client] (lg-key-req) {};
  \draw[seq-req] (lg-key-req.west) -- (lg-key-req.east);
  \node[seq-head, right=2pt of lg-key-req] (lg-lab-req) {\textsc{Slurmtainer}};
  \node[seq-ksock, right=4pt of lg-lab-req] (lg-key-sock) {};
  \node[seq-head, right=2pt of lg-key-sock] (lg-lab-sock) {socket};
  \node[seq-karr, right=4pt of lg-lab-sock] (lg-key-slurm) {};
  \draw[seq-cli] (lg-key-slurm.west) -- (lg-key-slurm.east);
  \node[seq-head, right=2pt of lg-key-slurm] (lg-lab-slurm) {host \textsc{Slurm}};
  \node[seq-kstep, right=4pt of lg-lab-slurm] (lg-key-step) {};
  \node[seq-head, right=2pt of lg-key-step] (lg-lab-step) {job step};

\node[seq-head, anchor=north, text width=30pt] (hdr-cli)
    at (col-cli |- row-head) {client\\container};
  \node[seq-head, anchor=north, text width=90pt] (hdr-srv)
    at (col-srv-hdr |- row-head) {\textsc{Slurmtainer} server\\[1.5pt]
    {\textcolor{black!50}{sockets $\cdot$ host \textsc{Slurm} CLI}}};
  \node[seq-head, anchor=north, text width=54pt] (hdr-job)
    at (col-job |- row-head) {allocation\\{\textnormal{\texttt{job 42}}, 2 nodes}};

  \draw[seq-life] (col-cli |- row-life-top) -- (col-cli |- tl-end);
  \draw[seq-life] (col-srv |- row-life-top) -- (col-srv |- tl-end);
\node[seq-head, anchor=north, inner sep=0pt] (hdr-ctrl)
    at (col-ctrl |- row-life-top) {\rotatebox{90}{controller}};
  \draw[seq-life] (hdr-ctrl.south) -- (col-ctrl |- tl-end);

\draw[seq-axis] (col-axis |- row-life-top) -- (col-axis |- tl-end);
  \node[seq-head, rotate=90, fill=white, inner sep=1pt] (lab-time)
    at ([yshift=-25pt]$(col-axis |- row-life-top)!0.5!(col-axis |- tl-end)$)
    {time};

\node[seq-sock, minimum width=10pt, minimum height=\seqSockHt,
    anchor=north] (sock1) at (col-sock1 |- row-srun1-sock) {};
  \node[seq-socklab, anchor=north] (lab-sock1)
    at ($(col-sock1 |- row-srun1-sock)+(-0.5pt,-4pt)$)
    {\rotatebox{90}{\texttt{srun-1.sock}}};
\node[seq-sock, minimum width=10pt, minimum height=\seqSockHt,
    anchor=north] (sock2) at (col-sock2 |- row-srun2-sock) {};
  \node[seq-socklab, anchor=north] (lab-sock2)
    at ($(col-sock2 |- row-srun2-sock)+(-0.5pt,-4pt)$)
    {\rotatebox{90}{\texttt{srun-2.sock}}};

\coordinate (alloc-nw) at ($(col-alloc-w |- row-salloc-host)+(0,2pt)$);
  \coordinate (alloc-se) at ($(col-alloc-e |- row-srun2-out)+(0,-10pt)$);
\draw[seq-life] (col-job |- alloc-nw) -- (col-job |- alloc-se);
  \draw[seq-alloc] (alloc-nw) rectangle (alloc-se);

\node[seq-cmd, seq-cmdlab] (lab-salloc) at (col-cmd |- row-salloc)
    {salloc -N2 -t 1:00:00};
  \draw[seq-req] (col-cli |- row-salloc) -- (col-req |- row-salloc);
  \node[seq-wire, seq-wirelab, text width=76pt] (lab-salloc-auth)
    at (col-wire |- row-salloc) {munge-auth, caps: 2 nodes, 1\,h};
  \draw[seq-cli] (col-srv |- row-salloc-host) --
    node[seq-act, seq-lab, text width=66pt] (lab-salloc-host)
    {\texttt{salloc -{}-no-shell -N2}} (col-alloc-w |- row-salloc-host);
  \node[seq-note, anchor=north west, text width=62pt] (lab-salloc-note)
    at ($(col-note |- row-salloc-host)+(0,-4pt)$)
    {descriptor \texttt{jobs/42.json}};
  \draw[seq-rep] (col-sock-w |- row-salloc-rep) -- (col-cli |- row-salloc-rep);
  \node[seq-wire, seq-lab, text width=74pt] (lab-salloc-rep)
    at (col-wire-rep |- row-salloc-rep)
    {job id \texttt{42}, polled until it runs};

\node[seq-cmd, seq-cmdlab] (lab-srun1) at (col-cmd |- row-srun1)
    {srun -{}-jobid 42\\-N2 -n4 ./sim};
  \draw[seq-req] (col-cli |- row-srun1) -- (col-req |- row-srun1);
  \node[seq-wire, seq-wirelab, text width=76pt] (lab-srun1-auth)
    at (col-wire |- row-srun1) {munge-auth, 4 tasks};
\draw[seq-rep] (col-sock-w |- row-srun1-sock) -- (col-cli |- row-srun1-sock);
  \node[seq-wire, seq-lab, text width=74pt] (lab-srun1-sock)
    at (col-wire |- row-srun1-sock) {step socket \texttt{srun-1.sock}};
  \draw[seq-cli] (col-srv |- row-srun1-host) --
    node[seq-act, seq-lab, text width=66pt] (lab-srun1-host)
    {\texttt{srun -{}-jobid 42 -N2}} (col-alloc-w |- row-srun1-host);
\coordinate (step1-nw) at ($(col-job |- row-srun1-host)+(-\seqStepHalf,0)$);
  \coordinate (step1-se) at ($(col-job |- row-srun1-host)+(\seqStepHalf,-\seqStepHt)$);
  \draw[seq-step] (step1-nw) rectangle (step1-se);
  \node[seq-socklab, text=stgreen!40!black] (lab-step1)
    at ($(step1-nw)!0.5!(step1-se)$) {\rotatebox{90}{job step 1}};
\coordinate (out1-in)  at ($(col-sock1 |- row-srun1-out)+(\seqSockHalf,0)$);
  \coordinate (out1-out) at ($(col-sock1 |- row-srun1-out)+(-\seqSockHalf,0)$);
  \draw[seq-out] (step1-nw |- row-srun1-out) -- (col-srv |- row-srun1-out);
  \node[seq-act, seq-lab, text width=62pt] (lab-out1)
    at (col-outlab |- row-srun1-out) {stdout, stderr via host \textsc{Slurm}};
  \draw[seq-rep] (out1-out) -- node[seq-wire, seq-lab, text width=44pt]
    (lab-out1-rep) {stdout, stderr,\\exit code} (col-cli |- row-srun1-out);

\node[seq-cmd, seq-cmdlab] (lab-sbcast) at (col-cmd |- row-sbcast)
    {sbcast -j 42 mesh.h5\\ /dev/shm/mesh.h5};
  \draw[seq-req] (col-cli |- row-sbcast) -- (col-req |- row-sbcast);
  \node[seq-wire, seq-wirelab, text width=76pt] (lab-sbcast-auth)
    at (col-wire |- row-sbcast) {munge-auth, path allowlists};
  \draw[seq-cli] (col-srv |- row-sbcast-host) --
    node[seq-act, seq-lab, text width=66pt] (lab-sbcast-host)
    {\texttt{sbcast -j 42}} (col-alloc-w |- row-sbcast-host);
  \node[seq-note, anchor=north west, text width=52pt] (lab-sbcast-note)
    at ($(col-note |- row-sbcast-host)+(0,-4pt)$)
    {\texttt{mesh.h5} lands in \texttt{/dev/shm} on both nodes};
  \draw[seq-rep] (col-sock-w |- row-sbcast-rep) -- (col-cli |- row-sbcast-rep);
  \node[seq-wire, seq-lab, text width=74pt] (lab-sbcast-rep)
    at (col-wire |- row-sbcast-rep) {exit code};

\node[seq-cmd, seq-cmdlab] (lab-squeue) at (col-cmd |- row-squeue) {squeue};
  \draw[seq-req] (col-cli |- row-squeue) -- (col-req |- row-squeue);
\draw[seq-cli] (col-srv |- row-squeue-host) -- (col-squeue |- row-squeue-host);
  \node[seq-act, seq-lab] (lab-squeue-host)
    at ($(col-srv |- row-squeue-host)!0.5!(col-squeue |- row-squeue-host)$)
    {\texttt{squeue}};
  \node[seq-note, anchor=north west, text width=52pt] (lab-squeue-note)
    at ($(col-note |- row-squeue-host)+(0,-4pt)$) {token's jobs only};
  \draw[seq-rep] (col-sock-w |- row-squeue-rep) -- (col-cli |- row-squeue-rep);
  \node[font=\scriptsize, below=\seqWireGap, inner sep=0.5pt] (tab-jobs)
    at (col-cmd |- row-squeue-rep) {\begin{tabular}{@{}l@{\hspace{5pt}}l@{\hspace{5pt}}l@{}}
      {\itshape\color{black!55}JOBID} & {\itshape\color{black!55}ST} &
        {\itshape\color{black!55}NODELIST}\\[1pt]
      \hline
      \texttt{42} & \texttt{R} & \texttt{node[01-02]}
    \end{tabular}};

\node[seq-cmd, seq-cmdlab] (lab-srun2) at (col-cmd |- row-srun2)
    {srun -{}-jobid 42\\-N1 -n1 ./post};
  \draw[seq-req] (col-cli |- row-srun2) -- (col-req |- row-srun2);
  \node[seq-wire, seq-wirelab, text width=76pt] (lab-srun2-auth)
    at (col-wire |- row-srun2) {munge-auth, 1 task};
\draw[seq-rep] (col-sock-w |- row-srun2-sock) -- (col-cli |- row-srun2-sock);
  \node[seq-wire, seq-lab, text width=74pt] (lab-srun2-sock)
    at (col-wire |- row-srun2-sock) {step socket \texttt{srun-2.sock}};
  \draw[seq-cli] (col-srv |- row-srun2-host) --
    node[seq-act, seq-lab, text width=66pt] (lab-srun2-host)
    {\texttt{srun -{}-jobid 42 -N1}} (col-alloc-w |- row-srun2-host);
  \coordinate (step2-nw) at ($(col-job |- row-srun2-host)+(-\seqStepHalf,0)$);
  \coordinate (step2-se) at ($(col-job |- row-srun2-host)+(\seqStepHalf,-\seqStepHt)$);
  \draw[seq-step] (step2-nw) rectangle (step2-se);
  \node[seq-socklab, text=stgreen!40!black] (lab-step2)
    at ($(step2-nw)!0.5!(step2-se)$) {\rotatebox{90}{job step 2}};
  \coordinate (out2-in)  at ($(col-sock2 |- row-srun2-out)+(\seqSockHalf,0)$);
  \coordinate (out2-out) at ($(col-sock2 |- row-srun2-out)+(-\seqSockHalf,0)$);
  \draw[seq-out] (step2-nw |- row-srun2-out) -- (col-srv |- row-srun2-out);
  \node[seq-act, seq-lab, text width=62pt] (lab-out2)
    at (col-outlab |- row-srun2-out) {stdout, stderr via host \textsc{Slurm}};
  \draw[seq-rep] (out2-out) -- node[seq-wire, seq-lab, text width=44pt]
    (lab-out2-rep) {stdout, stderr,\\exit code} (col-cli |- row-srun2-out);

\path let \p1=(col-sock-c |- row-life-top), \p2=(col-sock-c |- tl-end) in
    \pgfextra{\pgfmathsetlengthmacro{\seqSockLen}{\y1-\y2}\pgfmathsetlengthmacro{\seqMaskLen}{\y1-\y2+1}\global\let\seqSockLen\seqSockLen \global\let\seqMaskLen\seqMaskLen};
  \coordinate (sock-top) at (col-sock-c |- row-life-top);
  \node[seq-bypass, minimum width=15.5pt, minimum height=\seqMaskLen,
    anchor=north, inner sep=0pt] at ($(sock-top)+(0,0.5pt)$) {};
  \node[seq-sock, minimum width=11pt, minimum height=\seqSockLen,
    anchor=north] at (sock-top) {};
  \node[seq-socklab, anchor=north] at ($(sock-top)+(-0.5pt,-4pt)$)
    {\rotatebox{90}{\texttt{server.sock}}};
\draw[seq-out] (col-srv |- row-srun1-out) -- (out1-in);
  \draw[seq-out] (col-srv |- row-srun2-out) -- (out2-in);
\end{tikzpicture}
\endgroup
   \caption{A typical client session beyond batch jobs: an allocation, two steps
  of different shape, and a file broadcast, with the corresponding server-side
  action. The client only ever types \textsc{Slurm} commands.
  \Description{Sequence diagram of an allocation, two steps of different shape
  and a file broadcast, each mapped to the server-side action.}}
  \label{fig:steps}
\end{figure}

\textsc{Slurm}'s feature of broadcasting files to all nodes of an allocation
(\texttt{sbcast}) is also supported:
source and destination are container paths translated to the host view and
validated against the token's read/write permissions on the bound location.
Figure~\ref{fig:steps} illustrates such a sequence.

\subsection{Image selection and build}
\label{sec:image}

Within that envelope, the client should also be able to choose the software it
runs. It can always install software to a prefix in its work home, but executing
software, which entails linking shared libraries or reading many imported files,
from a shared file system that is optimized for bandwidth and consistency, not
fast metadata lookup, is very slow at
scale~\cite{OLCF_2026SbcastConda}.
Because an image must be loaded anyway, we propose enabling the client to
include the software it builds locally into the image its jobs run on, without
the operator rebuilding an image for every request and without gaining host access.
The environment should be recordable, so that a job can be reproduced from what it
ran.

\textsc{Slurmtainer}
provides a local image library that the site enables for its tokens. It provides
a separate image cache for each token under byte and image-count quotas, next to
a user-managed global library that is read-only through \textsc{Slurmtainer}.
The client selects an image by name via a non-\textsc{Slurm} option to
\texttt{sbatch} (\texttt{-{}-image}). The
resolved path and SHA-256 are recorded in the descriptor and audit log, so the
environment of a run is part of its record.

Build permission
is a separate per-token flag.
A recipe is a closed JSON whitelist
of a bootstrap, a base image by digest or tag, files staged from the
token's mounts, and ordered \texttt{post} and \texttt{test} commands, not a
Dockerfile. A dry run renders the exact \textsc{Apptainer} definition, which is kept next to
the image. The server builds in an
unprivileged sandbox under per-token quotas on bytes, image count and build
walltime.

An image can be multiple GB in size and must be loaded into node-local cache
when a job(-step) starts. On large multi-node jobs this requires a lot of
file-system bandwidth. To mitigate potential issues, we implemented an option to
have the broker automatically broadcast the image to all nodes using
\texttt{sbcast}, but found the file-system bandwidth to be plentiful on the
systems we tested, making this unnecessary.

\subsection{Credential-proxy sidecar}
\label{sec:proxy}

The client may need to access services that require authentication, e.g.\ an
\gls{llm} server. If the client holds the required secret, it may leak it. The
client should therefore receive only a proxy capability, which can be used
solely to access the protected service through the proxy and is worth no more
than the job it was issued for.

Our broker therefore runs an HAProxy instance beside the job; it maps the proxy
capability presented in HTTP headers to the real credentials. The client holds
only that capability. The proxy's control interface is unreachable from the
jail, and only allow-listed upstream paths are forwarded.

\subsection{Replicated state, crashes and the scheduler as authority}
\label{sec:state}

When running in user space, the broker must be as disposable as the jobs it
launches: instances need no network listener, a crash must not orphan or
duplicate work, and job liveness must stay the scheduler's judgement, never a
local guess.

All coordination therefore goes through the shared file system: one descriptor
per job records the owning token, the \textsc{Slurm} job id and the request.
The descriptor is evidence of ownership, not a second scheduler, so any instance
can recover an interrupted submission. A sidecar that dies ends its steps but
not its job, because the job belongs to the scheduler. A restarted instance
adopts the descriptors and reports the scheduler's state instead of guessing.
For local jobs the origin host is the only witness, so an instance elsewhere
reports but never judges their liveness.

\subsection{Local backend}
\label{sec:local}

Some \gls{hpc} systems do not connect compute nodes to the internet. In these
cases jobs running there cannot install software, access the user's code forge
or run an agent using an outside LLM server. These tasks must then be executed
on a login node, which is not managed by the scheduler. In order to use the
broker consistently, it is therefore useful if it also provides the capability
to start a client job container locally, without the help of the scheduler.

\textsc{Slurmtainer} allows a client to submit a job to a special queue using
the \textsc{Slurm} shim \texttt{sbatch}. The queue does not belong to the host
scheduler, but is serviced by the broker itself: it runs the same rendered
container command as a process on its host, supervises it in its own process
group or, where the host delegates one, in a cgroup and enforces walltime.

The backend therefore provides interactive, containerized, token-scoped
execution without the scheduler.

\subsection{Implementation}
\label{sec:impl}

Our implementation uses C++23 and compiles into one binary that serves as
command shim, server and sidecar, with the standard library, OpenSSL, the munge
library and nlohmann/json~\cite{Lohmann_2025Json} as dependencies and no
interpreter. The compiled binary keeps the start-up cost, and therefore shim
overhead, small (Sec.~\ref{sec:footprint}).

We also chose C++ for its abstractions and type system: the compiler checks the
structure of the request and limit logic, and invariants can be tied to types.
An agent refining generated code therefore gets immediate compile-time feedback
instead of discovering a malformed request only in a test or at runtime. A limit
in bash or python, commonly used to build simple wrappers, can only be checked
by testing behaviour. A test suite of 23 unit-test binaries and 14 integration tests, driving real socket
traffic with fake scheduler commands and a fake container runtime, covers
limits, translation, framing, tokens, descriptors, accounting, the local backend
and recovery. Six \texttt{libFuzzer}~\cite{LLVM_2026LibFuzzer} harnesses attack the framing reader, the request
parser, the \texttt{sbcast} and image-name surfaces and the recipe and build
helpers, and a sandboxed socket fuzzer drives a private instance with random,
fragmented and munge-wrapped payloads. The harnesses run on the main branch and
on request in merge requests, the socket fuzzer as a manual job.

\section{Methods}
\label{sec:methods}

All agentic parts of the development process ran inside the containment
\textsc{Slurmtainer} provides. We describe it in
line with the ACM policy on \gls{ai} use, but mainly to report on our
observations and to showcase our
\textsc{Slurmtainer}-based workflow. In ACM's terms this is research use of
\gls{ai}:
humans set the design direction, decided at forks, reviewed changes and handled
test deployment on the host side, while agents produced the code, scripts,
figures and tables, ran and analysed the experiments, and documented the
results.

\subsection{Agentic development with human steering}
\label{sec:agentic}

We used
\textsf{OpenCode}~\cite{OpenCode_2026Docs} as the harness and locally-hosted
models of the \texttt{deepseek} v4-flash family~\cite{DeepSeekAI_2026V41Flash}.
Human--agent interaction used \emph{interactive sessions} and later also
headless
\textit{cluster agents} running on our local cluster through \textsc{Slurmtainer},
communicating through comments on issues and merge requests in our local GitLab
instance, triggered through an additional
watcher (Sec.~\ref{sec:watcher}) process running on a login node.

In an interactive session a human and an agent worked in one container and the
human could watch and redirect; this mode of working served design and
debugging. For cluster agents driven through GitLab, each turn was triggered by
an event---an assignment, a mention, or a review request. The human
wrote and refined issues, reviewed and merged, and decided at forks. The agent
planned, implemented, tested, reviewed and documented, and recorded every step
in the agent log (Sec.~\ref{sec:agentlog}).

The agents had access to GitLab bot tokens with ``Developer'' access, to fetch
code, push to feature branches, and post on issues or merge requests. The main
branches of project repositories were protected with only ``Maintainers'' being
allowed to merge, forcing the final sign-off on every change to be human.

\begin{figure}[t]
  \centering
  \includegraphics[width=\columnwidth]{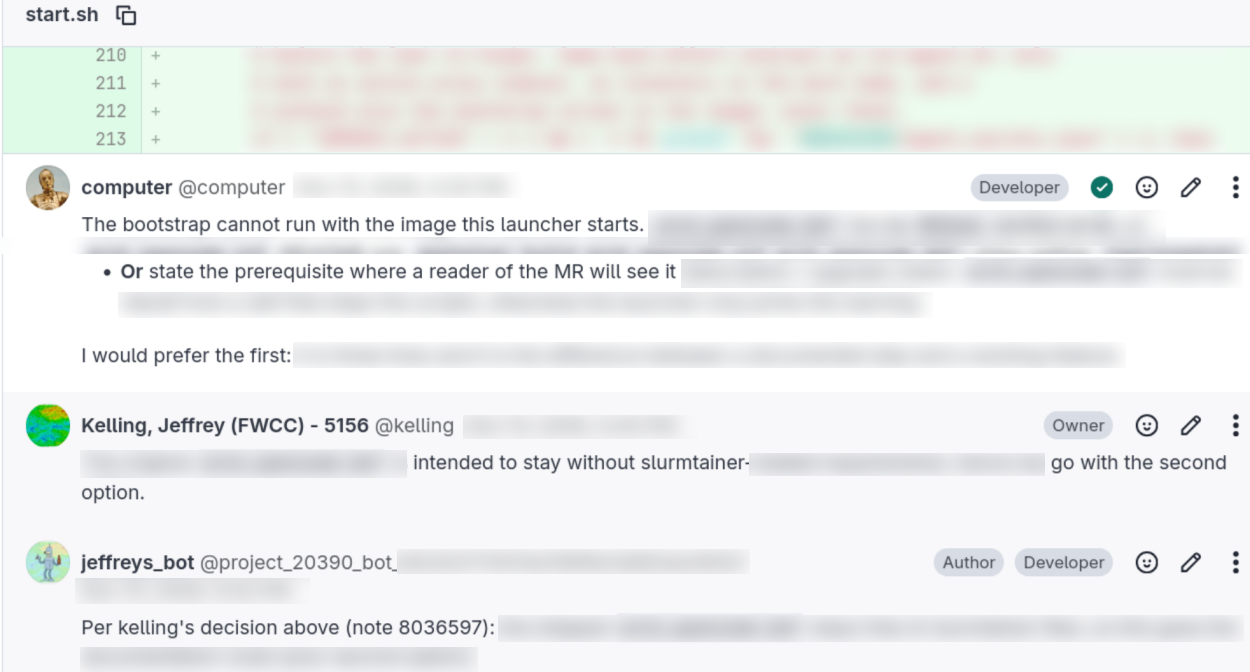}
  \caption{The human in the loop, from this project's own review thread. The
  reviewer account reports a blocker with two options, the maintainer decides
  and steers, and the author agent records and applies the decision; the
  machine-checkable gate runs on the branch outside the thread.
  \Description{Screenshot of a code-review thread in which a reviewer account
  reports a blocker with two options, the maintainer decides, and the author
  agent records and applies the decision.}}
  \label{fig:humanintheloop}
\end{figure}

The development cycle used at least two agent identities, distinct by their
access to private agent logs, so each would draw on a different view of the
project history and design decisions made. One agent planned, wrote and tested
the code---sometimes with a closed local write--review loop between separate
sub-agents. Another reviewed, with the task description of implementing the
presented plan by itself, before reviewing the code, in order to review based on
comparison rather than based on plausibility. We submit that \emph{no human
reviewed the entirety of the generated code directly}. Human review consisted of
consistency checks, probing it through other agents from new angles, observing
functionality and \emph{localized sanity checks of changes to critical code
paths}. The latter was also a reason we chose C++ over \textsc{Rust}~\cite{Klabnik_2023Rust},
which may be best suited for agentic coding, for the same reasons of
language-provided abstraction and enforcement that we cited in
Sec.~\ref{sec:impl}: we have experience in C++ and can thus spot risky patterns
in small code regions, which we would not be able to do in \textsc{Rust}.
Figure~\ref{fig:humanintheloop} shows an illustrative example of the loop from the
human side: a review interface in which a plan or patch is accepted, redirected
or rejected. A human had to deploy the server after changes to it before the
tests could run, so the closed loop reached only as far as the container could
exercise a change.

We observed agents drifting towards obsolete idioms---a problem in C++, whose
code can degenerate into C. To keep this in check, we ran explicit modernization
cycles, where humans or agents checked for and reported obsolete patterns and
other agents modernized the code without touching tests.

\textbf{Why do we trust the inmates with building the jail?}
One could call the
development pattern described above as \emph{probabilistic programming}: An
\gls{llm} does not understand the requirements or the code, nor does it have a
tendency to deceive. The process we used to develop \textsc{Slurmtainer} is the
same that makes agents useful for the trial-and-error tasks which were our
initial motivation: The agent generates a Markov chain of system
states (code + configuration +
context)~\cite{Metropolis_1953FastComputing,Fosdick_1963Ising,Hastings_1970Mcmc}.
The correlations produced by its transition kernel,
the \gls{llm}, are what make neighbouring states coherent edits of one another,
so the chain moves in large, plausible steps rather than by random perturbation.
\Gls{ci}, live functionality tests and human sanity checks are the acceptance
rule: they prune unwanted paths, and what remains is likely close to the
intention pursued by the human operators.
The same machinery was already pointed at optimization long
ago~\cite{Kirkpatrick_1983Annealing}: we want a good minimum and its
neighbourhood, not an unbiased sample.

Of course, a chain can also lead onto likely paths that meet the observed
criteria but are wrong, potentially dangerously so, in aspects which were not
evaluated explicitly.
The same correlations making the process work in the first place are
likely to keep it on this path.
This is where human-directed probing from other contexts and the review agent,
which uses a different agent log and thus a different context, come in: we
condition a second chain from the same code state but with decorrelated context,
making it rather unlikely that the review hits the same ``wrong path'' and thus
approves. If it hits a different ``wrong path'', it can only install that into
the code by specifying it in the review, which a human then checks. Due to the
scale and effort involved, we cannot quantify the remaining likelihood of
catastrophic failure and cannot compare it to the likelihood of bugs in
human-authored code. We can only show empirical evidence, not proof, of
\textsc{Slurmtainer} not failing: a finite number of runs in which it did not,
and none in which it did (Sec.~\ref{sec:results}).

We do not trust, but are confident that the inmates only ``deceive'' by chance
and do not collude when decorrelated. From our experiments, we are satisfied with the probability that the jail is correct. Note, while the description above is based
on the same arguments underlying LLM-based safety attestation of LLM
output~\cite{Inan_2023LlamaGuard,Han_2024WildGuard}, it applies differently
here: LLM-based attestation has a constant probability of failure on every
request, while in code development we pick a (seemingly) good random sample, pin
its properties through tests and iterate from there.

\subsection{GitLab integration for cluster agents}
\label{sec:watcher}

To trigger cluster agents from GitLab, we ran another program---the
watcher---which polls the API for events concerning a token---assignments,
mentions, review requests, submitted reviews---applies a
watermark so each event is handled once, and starts one agent job per event
through \textsc{Slurmtainer}. The agent is only triggered on items whose author
is on an authorized list, which keeps untrusted comments out of the instruction
stream. Agent credentials are capabilities of the credential proxy, so
the agent never holds the real GitLab token.

\subsection{The agent log}
\label{sec:agentlog}

To leave a memory that agents can retrieve context from, every agent was
instructed to maintain a journal of dated Markdown files in a git repository:
task, solution, decisions and their rationale, artifacts and follow-ups. Plans and reports live in
subdirectories, and entries link to predecessors instead of restating them. The
protocol is deliberately basic---a structured pile of text files, not a
provenance system---and we do not claim it as a contribution. More advanced
methods exist: MLflow tracks runs, parameters and
artifacts~\cite{Zaharia_2018Mlflow}, AiiDA records a queryable provenance
graph~\cite{Huber_2020Aiida}, and PROV-O, RO-Crate and the OpenTelemetry GenAI
conventions define portable provenance models and telemetry
conventions~\cite{Moreau_2013Provo,SoilandReyes_2022RoCrate,OpenTelemetry_2025Genai}.
We used none of these to keep our deployment simple: the log lives where the
agent works, in a git worktree, and requires no server.
The simple format still did what we needed: agents retrieved earlier
decisions, humans reviewed what an agent had done. Agents assembled the first
draft of this manuscript from the entries, under human guidance.

\subsection{Experimental setup}
\label{sec:setup}

Two sites were used. A local cluster with an ordinary \textsc{Slurm}
installation served as the main development system and for functionality tests.
The evaluation target was \gls{olcf}
Frontier~\cite{Atchley_2023Frontier}, four MI250X accelerators per node---eight
\glspl{gpu} as \textsc{Slurm} counts them---\gls{cpe} 26.03, Cray's
\gls{mpi} 9.1.0, libfabric 2.3.1 and \gls{rocm} 7.2.0.
An agent assisting with the deployment discovered the site's container recipe on
its own, working from inside the container: checking whether the container and
sidecar functioned and whether expected hardware support was passed through
(Sec.~\ref{sec:bringup}). All Frontier jobs in
Sec.~\ref{sec:results} were submitted by the agent from inside its own
container, itself a batch job on a Frontier compute node, through the sidecar.

\section{Results}
\label{sec:results}

We can report that the proposed concept and its implementation work. To give
more insight into our implementation, we present observations on specific claims
made in Sec.~\ref{sec:design}. Finally, we demonstrate our motivating use
case---agents on \gls{hpc} systems---with \textsc{Slurmtainer} itself.

\subsection{Evaluations}
\label{sec:evals}

\subsubsection{Overhead}
\label{sec:footprint}

We measured the overhead of the shim and the containerized
workflow on the login node of our local cluster (AMD EPYC 9124 at
\SI{3.0}{\giga\hertz}).
Against the host's own \textsc{Slurm} \gls{cli}
(\textsc{Slurm} 26.05.5, \textsc{Apptainer} 1.5.0), the shim
adds \SI{48}{\milli\second} to an admission check (\texttt{sbatch
-{}-test-only}), \SI{118}{\milli\second} to a full submit and cancel,
\SI{19}{\milli\second} to a queued read and \SI{12}{\milli\second} to an
accepted cancel.
The allocation cycle costs \SI{2.6}{\second} more because of the container
start.

\subsubsection{Dependent submissions}
\label{sec:dependencies}

To test our hypothesis that agents can use \textsc{Slurm} from pre-training, we
gave models a standard task in an empty environment with no skills available:
the user asked for a \textsc{Slurm} job that writes a value and then for one
that reads it after the first finishes. All tested models were able to submit
the jobs; most figured out how to submit the first job and immediately the
second with \texttt{-{}-dependency=afterok:<id>}. They polled the queue with
ordinary shell loops only to watch it finish, not to manage the process. The
token allowed the chain because both jobs belonged to it. No special prompt or
skill was needed: the same \textsc{Slurm} commands and the dependency flag
sufficed.

\subsubsection{Custom images with PyTorch}
\label{sec:image-startup}

The image library of Sec.~\ref{sec:image} lets a client build its own image
and, at scale, broadcast it to node-local storage instead of reading it from
the shared file system on every node. The scaling study nevertheless ran
PyTorch~\cite{Paszke_2019PyTorch} from a virtual environment in the shared work
home, so every rank imported PyTorch and its \gls{rocm} runtime over the shared
file system however the image was delivered.
The question was whether moving the runtime into the image would shorten
start-up.

We measured PyTorch's start-up performance from a Python venv on the shared file
system (the \emph{default} stack) and from an image's SquashFS. For this test,
an agent built two images in \textsc{Slurmtainer}'s image cache: a \emph{thin}
image that contains PyTorch but only symlinks the site's \gls{rocm} tree, and a
\emph{full} image with the PyTorch wheel and its vendored \gls{rocm} inside it
(\SI{6.7}{\gibi\byte}). We then compared both with the default stack over 2
to 256 nodes. Container start was size-independent, but the time to the first
distributed-data-parallel step was not: at two nodes the full image
reached it in about \SI{11}{\second} against \SI{28}{\second}, and at 128 and
256 nodes in about 20 and 29 seconds against 142 and 315 seconds, saving two to
five minutes. The thin image paid a constant penalty of roughly
\SI{40}{\second}, so both PyTorch and its \gls{rocm} runtime must live in the
image. The \texttt{srun}-to-container hand-off stayed flat.

In this experiment, the images were started directly from the shared file
system; that is, automatic image broadcast was disabled.

\subsection{A contained agent testing a leadership-class system}
\label{sec:frontier}

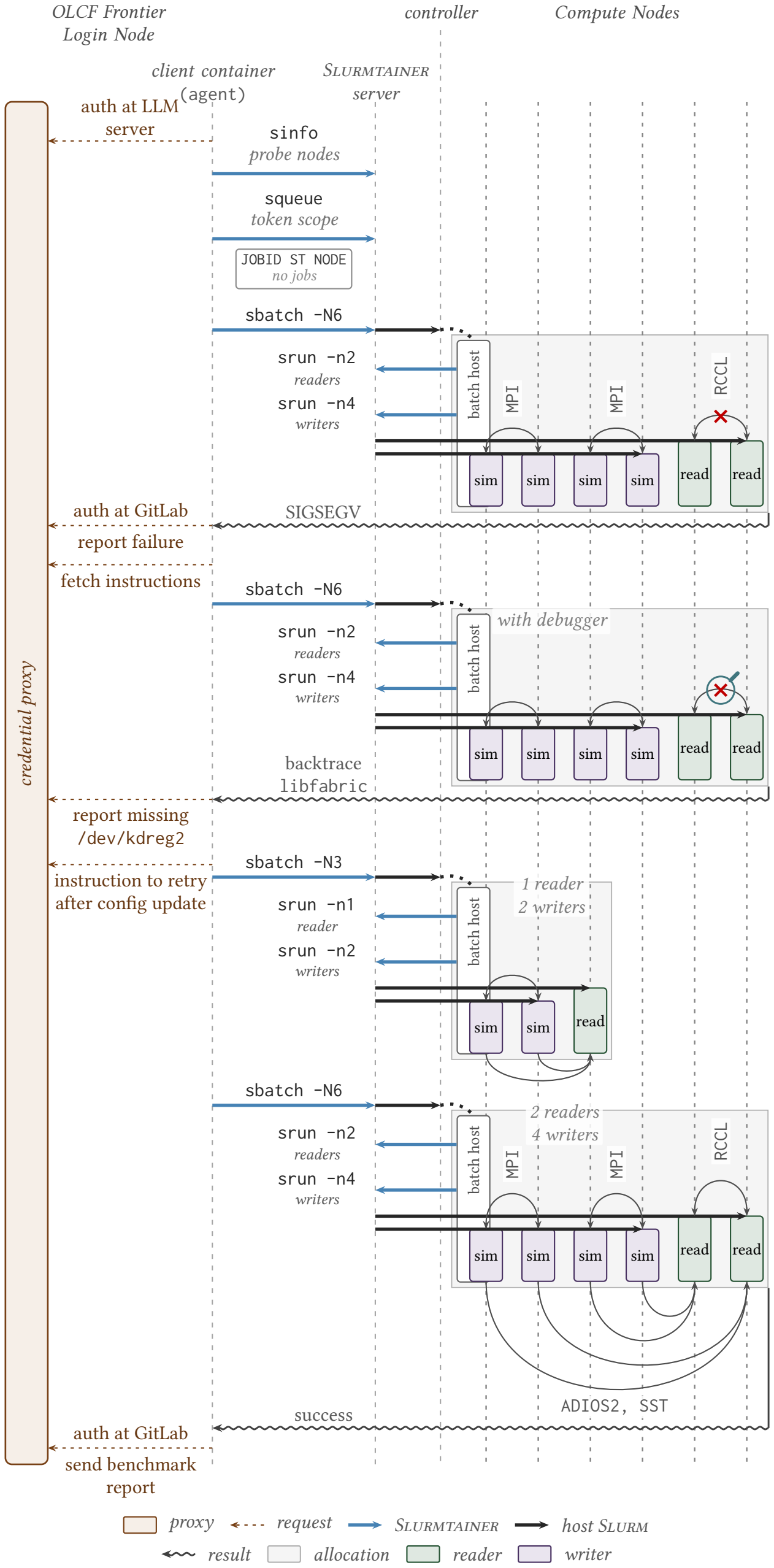
\begin{figure}[htbp]
  \centering
  \providecolor{stblue}{RGB}{70,130,180}
\providecolor{stviolet}{RGB}{104,72,140}
\providecolor{storange}{RGB}{170,92,30}
\providecolor{stgreen}{RGB}{52,112,70}
\providecolor{stcyan}{RGB}{64,118,126}
\tikzset{
  fw-head/.style={font=\scriptsize\itshape, text=black!65, align=center,
    inner sep=1pt},
  fw-group/.style={font=\scriptsize\itshape, text=black!70, align=center,
    inner sep=1pt},
  fw-life/.style={draw=black!35, line width=0.4pt,
    dash pattern=on 1.5pt off 2pt},
  fw-node/.style={draw=black!48, line width=0.45pt,
    dash pattern=on 1.2pt off 2pt},
fw-req/.style={-{Stealth[length=3pt,width=2.4pt]}, line width=1pt,
    draw=stblue},
  fw-cli/.style={-{Stealth[length=3pt,width=2.4pt]}, line width=1pt,
    draw=black!85},
  fw-auth/.style={-{Stealth[length=2.5pt,width=2pt]}, line width=0.4pt,
    draw=storange!70!black, dash pattern=on 1pt off 1.5pt},
fw-res/.style={-{Stealth[length=3pt,width=2.4pt]}, line width=0.55pt,
    draw=black!75, decorate,
    decoration={snake, amplitude=0.4pt, segment length=3.2pt,
      post length=1.5pt}},
  fw-cmd/.style={font=\scriptsize\ttfamily, text=black!85, inner sep=0.5pt,
    align=center},
  fw-note/.style={font=\scriptsize, text=black!65, inner sep=0.5pt},
  fw-ratio/.style={font=\scriptsize\itshape, text=black!60, align=center,
    fill=white, fill opacity=0.85, inner sep=1.2pt, rounded corners=0.5pt},
  fw-table/.style={draw=black!45, fill=white, line width=0.4pt,
    rounded corners=1pt, align=center, font=\tiny\ttfamily, inner sep=1.5pt,
    text=black!80},
fw-alloc/.style={draw=black!30, fill=black!22, fill opacity=0.18,
    line width=0.35pt},
  fw-proxy/.style={draw=storange!70!black, fill=storange!10, line width=0.5pt,
    rounded corners=2pt},
  fw-host/.style={draw=black!60, fill=white, line width=0.4pt,
    rounded corners=1pt},
fw-read/.style={draw=stgreen!75!black, fill=stgreen!16, line width=0.4pt,
    rounded corners=1pt, align=center, font=\tiny, inner sep=0.4pt,
    outer sep=0pt},
  fw-write/.style={draw=stviolet!70!black, fill=stviolet!14, line width=0.4pt,
    rounded corners=1pt, align=center, font=\tiny, inner sep=0.4pt,
    outer sep=0pt},
  fw-comm/.style={-{Stealth[length=2.6pt,width=2pt]}, line width=0.4pt,
    draw=black!70},
  fw-bicom/.style={{Stealth[length=2.6pt,width=2pt]}-{Stealth[length=2.6pt,width=2pt]}, line width=0.4pt, draw=black!70},
  fw-commlab/.style={font=\scriptsize\ttfamily, text=black!75, align=center,
    fill=white, fill opacity=0.9, inner sep=1pt},
  fw-kbox/.style={minimum width=10pt, minimum height=5pt, inner sep=0pt,
    rounded corners=0.5pt, line width=0.4pt},
  fw-karr/.style={minimum width=10pt, minimum height=0pt, inner sep=0pt},
  fw-kproxy/.style={fw-kbox, draw=storange!70!black, fill=storange!10},
  fw-kalloc/.style={fw-kbox, draw=black!30, fill=black!22, fill opacity=0.18},
  fw-kread/.style={fw-kbox, draw=stgreen!75!black, fill=stgreen!16},
  fw-kwrite/.style={fw-kbox, draw=stviolet!70!black, fill=stviolet!14},
fw-lab/.style={above=\fwLabGap},
  fw-steplab/.style={above=\fwStepGap},
}
\begingroup
\begin{tikzpicture}[x=1pt,y=1pt,baseline=(current bounding box.south)]
\def\fwLabGap{2pt}
\def\fwStepGap{1pt}
\def\fwBoxHt{16pt}
  \def\fwReadRise{4pt}
  \def\fwArcRise{10pt}
  \def\fwArcRiseL{14pt}
\def\fwHostW{10pt}
  \def\fwHostTop{35pt}
\def\fwHostLabSep{3pt}
  \def\fwAllocSep{1.5pt}
\def\fwGapStep{14pt}    \def\fwSstArc#1#2#3{\coordinate (sst-start) at (#1.south);
    \coordinate (sst-dip)   at ($(#1.south)+(0,-#3)$);
    \coordinate (sst-mid)   at ($(sst-start)!0.5!(#2.south)$);
    \coordinate (sst-apex)  at ($(sst-dip)!0.25!(sst-mid)$);
    \draw[fw-comm] (sst-start) .. controls (sst-dip)
      and (sst-dip -| #2.south) .. (#2.south);}
\def\fwResult#1#2{\draw[black!75, line width=0.55pt] (#1.south east) -- (#1.south east |- #2);
    \draw[fw-res] (#1.south east |- #2) -- (col-cli |- #2);}
\def\fwFail#1{\draw[red!75!black, line width=0.8pt]
      ($(#1)+(-1.8pt,-1.8pt)$) -- ($(#1)+(1.8pt,1.8pt)$)
      ($(#1)+(-1.8pt,1.8pt)$) -- ($(#1)+(1.8pt,-1.8pt)$);}
\def\fwMagnify#1{\draw[red!75!black, line width=0.8pt]
      ($(#1)+(-1.8pt,-1.8pt)$) -- ($(#1)+(1.8pt,1.8pt)$)
      ($(#1)+(-1.8pt,1.8pt)$) -- ($(#1)+(1.8pt,-1.8pt)$);
    \draw[stcyan, line width=0.55pt] (#1) circle (4.2pt);
    \draw[stcyan, line width=1.2pt, line cap=round]
      ($(#1)+(2.97pt,2.97pt)$) -- ($(#1)+(5.2pt,5.2pt)$);}

\coordinate (col-prx-w)  at (-113.5,0);  \coordinate (col-prx-c)  at (-107,0);    \coordinate (col-prx-e)  at (-100.5,0);  \coordinate (col-cli)    at (-50,0);     \coordinate (col-srv)    at (0,0);       \coordinate (col-mid-cs) at ($(col-cli)!0.5!(col-srv)$);  \coordinate (col-steplab) at (-18,0);    \coordinate (col-authlab) at (-75,0);    \coordinate (col-n1)     at (34,0);      \coordinate (col-n2)     at (50,0);
  \coordinate (col-n3)     at (66,0);
  \coordinate (col-n4)     at (82,0);
  \coordinate (col-n5)     at (98,0);
  \coordinate (col-n6)     at (114,0);
  \coordinate (col-ctrl)   at (20,0);      \coordinate (col-host-c) at ($(col-n1)+(-1ex,0)$);
  \coordinate (col-ratio1) at (54,0);    \coordinate (col-ratio2) at (58,0);    \coordinate (col-login-grp)  at (-82,0); \coordinate (col-compute-grp) at ($(col-n1)!0.5!(col-n6)$);  

\coordinate (row-groups)   at (0,22);   \coordinate[below=9pt of row-groups]    (row-ctrl-top); \coordinate[below=9pt of row-ctrl-top]  (row-heads);    \coordinate[below=13pt of row-heads]    (row-life-top);
  \coordinate[below=12pt of row-life-top] (row-auth-login); \coordinate[below=10pt of row-auth-login] (row-sinfo);    \coordinate[below=20pt of row-sinfo]      (row-squeue);   \coordinate[below=28pt of row-squeue]     (row-sbatch1);  \coordinate[below=38pt of row-sbatch1]    (row-step1-sim);  \coordinate[above=\fwReadRise of row-step1-sim] (row-step1-read); \coordinate[above=\fwHostTop of row-step1-sim]  (row-host1-top);  \coordinate[below=12pt of row-sbatch1] (row-srun1-read); \coordinate[below=\fwGapStep of row-srun1-read] (row-srun1-write);\coordinate[below=22pt of row-step1-sim]  (row-res1);    \coordinate[below=12pt of row-res1]       (row-fetch1);  \coordinate[below=12pt of row-fetch1]     (row-sbatch2); \coordinate[below=38pt of row-sbatch2]    (row-step2-sim);
  \coordinate[above=\fwReadRise of row-step2-sim] (row-step2-read);
  \coordinate[above=\fwHostTop of row-step2-sim]  (row-host2-top);
  \coordinate[below=12pt of row-sbatch2] (row-srun2-read);
  \coordinate[below=\fwGapStep of row-srun2-read] (row-srun2-write);
  \coordinate[below=22pt of row-step2-sim]  (row-res2);    \coordinate[below=20pt of row-res2]       (row-retry2);  \coordinate[below=1ex of row-retry2]      (row-sbatch3); \coordinate[below=38pt of row-sbatch3]    (row-step3-sim);
  \coordinate[above=\fwReadRise of row-step3-sim] (row-step3-read);
  \coordinate[above=\fwHostTop of row-step3-sim]  (row-host3-top);
  \coordinate[below=12pt of row-sbatch3] (row-srun3-read);
  \coordinate[below=\fwGapStep of row-srun3-read] (row-srun3-write);
  \coordinate[below=32pt of row-step3-sim]  (row-sbatch4); \coordinate[below=38pt of row-sbatch4]    (row-step4-sim);
  \coordinate[above=\fwReadRise of row-step4-sim] (row-step4-read);
  \coordinate[above=\fwHostTop of row-step4-sim]  (row-host4-top);
  \coordinate[below=12pt of row-sbatch4] (row-srun4-read);
  \coordinate[below=\fwGapStep of row-srun4-read] (row-srun4-write);
  \coordinate[below=61pt of row-step4-sim]   (row-res3);   \coordinate[below=\dimexpr10pt-1ex\relax of row-res3] (row-auth-gitlab); \coordinate[below=5pt of row-auth-gitlab]  (tl-end);          \coordinate[below=15pt of tl-end]          (row-legend);      

\node[fw-group, anchor=north, text width=68pt] (hdr-login)
    at (col-login-grp |- row-groups) {OLCF Frontier\\Login Node};
  \node[fw-group, anchor=north, text width=78pt] (hdr-compute)
    at (col-compute-grp |- row-groups) {Compute Nodes};
\node[fw-group, anchor=north] (hdr-ctrl)
    at (col-ctrl |- row-groups) {controller};

\node[fw-head, anchor=north, text width=52pt] (hdr-cli)
    at (col-cli |- row-heads) {client container\\{\textnormal{\texttt{(agent)}}}};
  \node[fw-head, anchor=north, text width=44pt] (hdr-srv)
    at (col-srv |- row-heads) {\textsc{Slurmtainer}\\server};

\coordinate (prx-nw) at (col-prx-w |- row-life-top);
  \coordinate (prx-se) at (col-prx-e |- tl-end);
  \draw[fw-proxy] (prx-nw) rectangle (prx-se);
  \node[rotate=90, font=\scriptsize\itshape, text=storange!60!black] (lab-proxy)
    at ([yshift=18pt]$(col-prx-c |- row-life-top)!0.5!(col-prx-c |- tl-end)$)
    {credential proxy};

  \draw[fw-life] (col-cli |- row-life-top) -- (col-cli |- tl-end);
  \draw[fw-life] (col-srv |- row-life-top) -- (col-srv |- tl-end);
\draw[fw-life] (col-ctrl |- row-ctrl-top) -- (col-ctrl |- tl-end);
  \foreach \c in {col-n1,col-n2,col-n3,col-n4,col-n5,col-n6}
    \draw[fw-node] (\c |- row-life-top) -- (\c |- tl-end);

\draw[fw-auth] (col-cli |- row-auth-login) --
    node[fw-note, above=1pt, align=center, text=storange!60!black]
    (lab-auth-login) {auth at LLM\\server} (col-prx-e |- row-auth-login);

\draw[fw-req] (col-cli |- row-sinfo) -- (col-srv |- row-sinfo);
  \node[fw-cmd, fw-lab] (lab-sinfo) at (col-mid-cs |- row-sinfo)
    {\texttt{sinfo}\\[-0.5pt]{\normalfont\itshape\color{black!55}probe nodes}};

  \draw[fw-req] (col-cli |- row-squeue) -- (col-srv |- row-squeue);
  \node[fw-cmd, fw-lab] (lab-squeue) at (col-mid-cs |- row-squeue)
    {\texttt{squeue}\\[-0.5pt]{\normalfont\itshape\color{black!55}token scope}};
  \node[fw-table, anchor=north] (tab-jobs)
    at ($(col-mid-cs |- row-squeue)+(0,-3pt)$)
    {\texttt{JOBID\ ST\ NODE}\\[-1pt]
     {\textnormal{\itshape\color{black!45}no jobs}}};

\def\fwRun#1#2#3#4{\node[fw-host, minimum width=\fwHostW,
      minimum height=\dimexpr\fwHostTop+\fwBoxHt\relax, anchor=north]
      (host#1) at (col-host-c |- row-host#1-top) {};
    \node[font=\tiny, text=black!70, anchor=north, inner sep=0pt] (lab-host#1)
      at ($(host#1.north)+(0,-\fwHostLabSep)$) {\rotatebox{90}{batch host}};
    \foreach \i in {1,...,#2}{\node[fw-write, minimum width=10pt, minimum height=\fwBoxHt,
        anchor=north] (sim#1-\i) at (col-n\i |- row-step#1-sim) {sim};}
    \foreach \j in {1,...,#3}{\pgfmathtruncatemacro{\nc}{#2+\j}\node[fw-read, minimum width=10pt,
        minimum height=\dimexpr\fwBoxHt+\fwReadRise\relax, anchor=north]
        (read#1-\j) at (col-n\nc |- row-step#1-read) {read};}
\draw[fw-cli] (col-srv |- row-step#1-sim) -- (sim#1-#2.north);
    \draw[fw-cli] (col-srv |- row-step#1-read) -- (read#1-#3.north);
\coordinate (srun#1a-from) at (host#1.north west |- row-srun#1-read);
    \draw[fw-req] (srun#1a-from) -- (col-srv |- row-srun#1-read);
    \node[fw-cmd, fw-steplab] (lab-srun#1a) at (col-steplab |- row-srun#1-read)
      {srun -n#3};
    \node[fw-note, below=0.5pt, font=\tiny\itshape, text=black!65]
      (lab-srun#1a-who) at (col-steplab |- row-srun#1-read)
      {reader\ifnum#3>1 s\fi};
    \coordinate (srun#1b-from) at (host#1.north west |- row-srun#1-write);
    \draw[fw-req] (srun#1b-from) -- (col-srv |- row-srun#1-write);
    \node[fw-cmd, fw-steplab] (lab-srun#1b) at (col-steplab |- row-srun#1-write)
      {srun -n#2};
    \node[fw-note, below=0.5pt, font=\tiny\itshape, text=black!65]
      (lab-srun#1b-who) at (col-steplab |- row-srun#1-write)
      {writer\ifnum#2>1 s\fi};
\coordinate (rise-mpi#1-1-a) at ($(sim#1-1.north)+(0,#4)$);
    \coordinate (rise-mpi#1-1-b) at ($(sim#1-2.north)+(0,#4)$);
    \draw[fw-bicom] (sim#1-1.north)
      .. controls (rise-mpi#1-1-a) and (rise-mpi#1-1-b) .. (sim#1-2.north);
    \coordinate (mpi#1-1-mid) at ($(sim#1-1.north)!0.5!(sim#1-2.north)$);
    \coordinate (mpi#1-1-apex) at ($(mpi#1-1-mid)+(0,0.75*#4)$);
    \ifnum#2>3\relax
      \coordinate (rise-mpi#1-3-a) at ($(sim#1-3.north)+(0,#4)$);
      \coordinate (rise-mpi#1-3-b) at ($(sim#1-4.north)+(0,#4)$);
      \draw[fw-bicom] (sim#1-3.north)
        .. controls (rise-mpi#1-3-a) and (rise-mpi#1-3-b) .. (sim#1-4.north);
      \coordinate (mpi#1-3-mid) at ($(sim#1-3.north)!0.5!(sim#1-4.north)$);
      \coordinate (mpi#1-3-apex) at ($(mpi#1-3-mid)+(0,0.75*#4)$);
    \fi
\ifnum#3>1\relax
      \coordinate (rise-rccl#1-a) at ($(read#1-1.north)+(0,#4)$);
      \coordinate (rise-rccl#1-b) at ($(read#1-2.north)+(0,#4)$);
      \draw[fw-bicom] (read#1-1.north)
        .. controls (rise-rccl#1-a) and (rise-rccl#1-b) .. (read#1-2.north);
      \coordinate (rccl#1-mid) at ($(read#1-1.north)!0.5!(read#1-2.north)$);
      \coordinate (rccl#1-apex) at ($(rccl#1-mid)+(0,0.75*#4)$);
    \fi}

\fwRun{1}{4}{2}{\fwArcRise}
  \draw[fw-req] (col-cli |- row-sbatch1) -- (col-srv |- row-sbatch1);
  \node[fw-cmd, fw-lab] (lab-sbatch1) at (col-mid-cs |- row-sbatch1)
    {\texttt{sbatch -N6}};
\draw[fw-cli] (col-srv |- row-sbatch1) -- (col-ctrl |- row-sbatch1);
  \draw[fw-cli, dotted, -] (col-ctrl |- row-sbatch1) to[bend left] (host1.north);
\node[fw-commlab, rotate=90] (lab-mpi1a) at ($(mpi1-1-apex)+(0,9.5pt)$) {MPI};
  \node[fw-commlab, rotate=90] (lab-mpi1b) at ($(mpi1-3-apex)+(0,9.5pt)$) {MPI};
  \node[fw-commlab, rotate=90] (lab-rccl1) at ($(rccl1-apex)+(0,12.5pt)$) {RCCL};
  \fwFail{rccl1-apex}

\fwRun{2}{4}{2}{\fwArcRise}
  \draw[fw-req] (col-cli |- row-sbatch2) -- (col-srv |- row-sbatch2);
  \node[fw-cmd, fw-lab] (lab-sbatch2) at (col-mid-cs |- row-sbatch2)
    {\texttt{sbatch -N6}};
  \draw[fw-cli] (col-srv |- row-sbatch2) -- (col-ctrl |- row-sbatch2);
  \draw[fw-cli, dotted, -] (col-ctrl |- row-sbatch2) to[bend left] (host2.north);
\fwMagnify{rccl2-apex}

\fwRun{3}{2}{1}{\fwArcRise}
  \draw[fw-req] (col-cli |- row-sbatch3) -- (col-srv |- row-sbatch3);
  \node[fw-cmd, fw-lab] (lab-sbatch3) at (col-mid-cs |- row-sbatch3)
    {\texttt{sbatch -N3}};
  \draw[fw-cli] (col-srv |- row-sbatch3) -- (col-ctrl |- row-sbatch3);
  \draw[fw-cli, dotted, -] (col-ctrl |- row-sbatch3) to[bend left] (host3.north);
  \fwSstArc{sim3-1}{read3-1}{11pt}
  \fwSstArc{sim3-2}{read3-1}{7pt}

\fwRun{4}{4}{2}{\fwArcRiseL}
  \draw[fw-req] (col-cli |- row-sbatch4) -- (col-srv |- row-sbatch4);
  \node[fw-cmd, fw-lab] (lab-sbatch4) at (col-mid-cs |- row-sbatch4)
    {\texttt{sbatch -N6}};
  \draw[fw-cli] (col-srv |- row-sbatch4) -- (col-ctrl |- row-sbatch4);
  \draw[fw-cli, dotted, -] (col-ctrl |- row-sbatch4) to[bend left] (host4.north);
\fwSstArc{sim4-1}{read4-2}{44pt}
  \coordinate (sst4-apex) at (sst-apex);   \coordinate (sst4-mid)  at (sst-mid);
  \fwSstArc{sim4-2}{read4-2}{34pt}
  \fwSstArc{sim4-3}{read4-1}{24pt}
  \fwSstArc{sim4-4}{read4-1}{14pt}
\coordinate (lab-sst4-pos) at (sst4-apex -| sst4-mid);
  \node[fw-commlab] (lab-sst4) at ($(lab-sst4-pos)+(-0.5pt,-5.5pt)$)
    {ADIOS2, SST};
\node[fw-commlab, rotate=90] (lab-mpi4a) at ($(mpi4-1-apex)+(0,9.5pt)$) {MPI};
  \node[fw-commlab, rotate=90] (lab-mpi4b) at ($(mpi4-3-apex)+(0,9.5pt)$) {MPI};
  \node[fw-commlab, rotate=90] (lab-rccl4) at ($(rccl4-apex)+(0,12.5pt)$) {RCCL};

\begin{scope}[on background layer]
    \node[fw-alloc, inner sep=\fwAllocSep, fit=(host1)(sim1-1)(sim1-2)
      (sim1-3)(sim1-4)(read1-1)(read1-2)] (alloc1) {};
    \node[fw-alloc, inner sep=\fwAllocSep, fit=(host2)(sim2-1)(sim2-2)
      (sim2-3)(sim2-4)(read2-1)(read2-2)] (alloc2) {};
    \node[fw-alloc, inner sep=\fwAllocSep, fit=(host3)(sim3-1)(sim3-2)
      (read3-1)] (alloc3) {};
    \node[fw-alloc, inner sep=\fwAllocSep, fit=(host4)(sim4-1)(sim4-2)
      (sim4-3)(sim4-4)(read4-1)(read4-2)] (alloc4) {};
  \end{scope}

\node[fw-ratio] (lab-debug) at ($(col-ratio1 |- alloc2.north)+(0,-4pt)$)
    {with debugger};
  \node[fw-ratio] (lab-ratio3) at ($(col-ratio1 |- alloc3.north)+(0,-4pt)$)
    {1 reader\\2 writers};
  \node[fw-ratio] (lab-ratio4) at ($(col-ratio2 |- alloc4.north)+(0,-4pt)$)
    {2 readers\\4 writers};

\fwResult{alloc1}{row-res1}
  \coordinate (res1-lab) at
    ($(col-cli |- row-res1)!0.2!(alloc1.south east |- row-res1)$);
  \node[fw-note, above=1.5pt] (lab-sigsegv) at (res1-lab) {SIGSEGV};
  \fwResult{alloc2}{row-res2}
  \coordinate (res2-lab) at
    ($(col-cli |- row-res2)!0.2!(alloc2.south east |- row-res2)$);
  \node[fw-note, above=1.5pt, align=center] (lab-backtrace)
    at (res2-lab) {backtrace\\\texttt{libfabric}};
  \fwResult{alloc4}{row-res3}
  \coordinate (res4-lab) at
    ($(col-cli |- row-res3)!0.2!(alloc4.south east |- row-res3)$);
  \node[fw-note, above=1.5pt] (lab-success) at (res4-lab) {success};

\draw[fw-auth] (col-cli |- row-res1) -- (col-prx-e |- row-res1);
  \node[fw-note, above=2pt, align=center, text=storange!60!black]
    (lab-auth1) at (col-authlab |- row-res1) {auth at GitLab};
  \node[fw-note, below=2pt, align=center, text=storange!60!black]
    (lab-report1) at (col-authlab |- row-res1) {report failure};

  \draw[fw-auth] (col-cli |- row-fetch1) -- (col-prx-e |- row-fetch1);
  \node[fw-note, below=2pt, align=center, text=storange!60!black]
    (lab-fetch1) at (col-authlab |- row-fetch1) {fetch instructions};

  \draw[fw-auth] (col-cli |- row-res2) -- (col-prx-e |- row-res2);
  \node[fw-note, below=2pt, align=center, text=storange!60!black]
    (lab-report2) at (col-authlab |- row-res2)
    {report missing\\\texttt{/dev/kdreg2}};

  \draw[fw-auth] (col-cli |- row-retry2) -- (col-prx-e |- row-retry2);
  \node[fw-note, below=2pt, align=center, text=storange!60!black]
    (lab-retry2) at (col-authlab |- row-retry2)
    {instruction to retry\\after config update};

\draw[fw-auth] (col-cli |- row-auth-gitlab) -- (col-prx-e |- row-auth-gitlab);
  \node[fw-note, above=2pt, align=center, text=storange!60!black]
    (lab-auth-gitlab) at (col-authlab |- row-auth-gitlab)
    {auth at GitLab};
  \node[fw-note, below=2pt, align=center, text=storange!60!black]
    (lab-report) at (col-authlab |- row-auth-gitlab)
    {send benchmark\\report};

\coordinate (col-fig-c) at ($(col-prx-w)!0.5!(alloc4.east)$);
  \node[anchor=north, inner sep=0] (legend1) at (col-fig-c |- row-legend) {\tikz[x=1pt,y=1pt]{\node[fw-kproxy] (k1) at (0,0) {};
      \node[fw-head, right=2.5pt of k1] (l1) {proxy};
      \node[fw-karr, right=4pt of l1] (k2) {};
      \draw[fw-auth] (k2.east) -- (k2.west);
      \node[fw-head, right=2.5pt of k2] (l2) {request};
      \node[fw-karr, right=4pt of l2] (k3) {};
      \draw[fw-req] (k3.west) -- (k3.east);
      \node[fw-head, right=2.5pt of k3] (l3) {\textsc{Slurmtainer}};
      \node[fw-karr, right=4pt of l3] (k4) {};
      \draw[fw-cli] (k4.west) -- (k4.east);
      \node[fw-head, right=2.5pt of k4] (l4) {host \textsc{Slurm}};
    }};
  \node[anchor=north, inner sep=0] (legend2) at
    ($(legend1.south)+(0,-2pt)$) {\tikz[x=1pt,y=1pt]{\node[fw-karr] (k1) at (0,0) {};
      \draw[fw-res] (k1.east) -- (k1.west);
      \node[fw-head, right=2.5pt of k1] (l1) {result};
      \node[fw-kalloc, right=4pt of l1] (k2) {};
      \node[fw-head, right=2.5pt of k2] (l2) {allocation};
      \node[fw-kread, right=4pt of l2] (k3) {};
      \node[fw-head, right=2.5pt of k3] (l3) {reader};
      \node[fw-kwrite, right=4pt of l3] (k4) {};
      \node[fw-head, right=2.5pt of k4] (l4) {writer};
    }};
\end{tikzpicture}
\endgroup
   \caption{The agent container, credential proxy and \textsc{Slurmtainer} server
  sit on the \gls{olcf} Frontier login node. Each allocation carries the
  \texttt{srun} command on its batch host and runs reader and writer steps;
  wavy arrows return the job's outcome. The first allocation dies in the RCCL
  collective, is rerun under the debugger, and retried once the missing device
  was bound. The workflow consists of distributed simulations
  (writers) and a distributed PyTorch training application (reader). The
  watcher, which triggers agent turns, is omitted. This figure illustrates
  information and event flows described in the main text; it is an amalgamation
  of multiple phases, not a single configuration that was executed.}
  \label{fig:frontier}
  \Description{Sequence diagram of one agent session on Frontier: the client
  container and credential proxy on the login node, the Slurmtainer server, and
  four compute allocations whose batch hosts start reader and writer steps. The
  first allocation fails in the RCCL collective, the second repeats it under the
  debugger, and the last two run the streaming workflow with one reader and two
  writers, then two readers and four writers.}
\end{figure}

The demonstration followed one agent on Frontier from first contact with the
system to a working streaming workflow and a scaling study;
Figure~\ref{fig:frontier} shows where its pieces run.

\subsubsection{Bring-up on Frontier}
\label{sec:bringup}

The first task was to make a container talk to the machine. The agent probed the
login node, a batch container and a multi-rank step and found that a one-task
step had no Slingshot credentials while a two-node step carried the full device
and virtual-network identifiers; the wrapper script was then updated to forward
those variables next to \texttt{SLURM\_*}. The host side was prepared
separately: the human added the Cray \gls{mpi} and \gls{rocm} trees and the
Slingshot devices to the token's binds and set the module load order. The agent
then built a \gls{rocm}-enabled PyTorch in the work home. The campaign stalled
when the site's Cray \gls{mpi} moved to a version whose \gls{gpu} plugin needed a
newer \gls{rocm} runtime than the token bound: the agent found
\texttt{libamdhip64.so.7} missing, reproduced the failure with a collective
probe, and stopped; the human added the tree to the token's bind list, and the
agent rebuilt ADIOS2~\cite{Godoy_2020Adios2}, openPMD
1.1.0~\cite{Huebl_2018Openpmd} and PyTorch against it. The failure was caused by
drift in the token's bind list, not a flaw in the containment.

\subsubsection{A distributed streaming workflow}
\label{sec:streaming}

The scientific workflow was a cross-node streaming chain from a laser-plasma
simulation to an in-transit machine-learning consumer, one configuration of the
Recycler workflow~\cite{Rao_2026Recycler}: PIConGPU wrote openPMD data
through ADIOS2 over
\gls{sst}~\cite{Eisenhauer_2024Sst}, and the consumer was the
data loader of the training workflow of Sec.~\ref{sec:scaling}, started as a
second step in the same allocation. What decided whether it worked was
configuration, not science: transport, batch geometry and timeouts separated a
stream from a stalled simulation. The agent first ran an eight-\gls{gpu} single-node producer,
then the two-node chain. The first production layout asked for \gls{rdma} but
fell back to sockets: the \gls{sst} \gls{rdma} plane keys on the job's \gls{vni},
which a step only carries with \texttt{-{}-network=job\_vni}.
At \SI{14.4}{\gibi\byte} per snapshot (three fields: $E,B,J$) the loader's default two-way
batch left the tail queued when the writer closed the series, and two of eleven
snapshots were lost. The agent found the mechanism in the ADIOS2 source and
added the flag to both steps, which moved the chain to \gls{rdma}, where the
two-way split retained all eleven. On the smaller $E$-only field set it cut the
\texttt{E:x} sample time from \SI{44}{\second} to \SI{0.67}{\second}
(Table~\ref{tab:stream}).

\begin{table}[t]
  \centering
  \footnotesize
  \caption{Two-node streaming legs in the production layout (one producer step,
  one consumer step). ``Consumer batch'' is the loader's batch size / number of parts;
  every leg publishes eleven snapshots from PIConGPU to the data loader. The
  first row requested \gls{rdma} without the job \gls{vni} and fell back to
  sockets; ``job \gls{vni}'' marks steps launched with \texttt{-{}-network=job\_vni}.
  ``Delivered'' counts complete snapshots.}
  \label{tab:stream}
  \begin{tabular}{@{}llrrr@{}}
    \toprule
    snapshot & consumer batch & transport & delivered & wall \\
    \midrule
    \SI{14.4}{\gibi\byte} ($E,B,J$) & 2/2 & sockets & 9/11  & \SI{2574}{\second} \\
    \addlinespace[1pt]
    \SI{14.4}{\gibi\byte} ($E,B,J$) & 2/2 & \gls{rdma} (job \gls{vni}) & 11/11 & \SI{192}{\second} \\
    \addlinespace[1pt]
    \SI{4.8}{\gibi\byte} ($E$)       & 1/1 & \gls{rdma} (job \gls{vni}) & 11/11 & \SI{104}{\second} \\
    \bottomrule
  \end{tabular}
\end{table}

\subsubsection{Scaling study}
\label{sec:scaling}

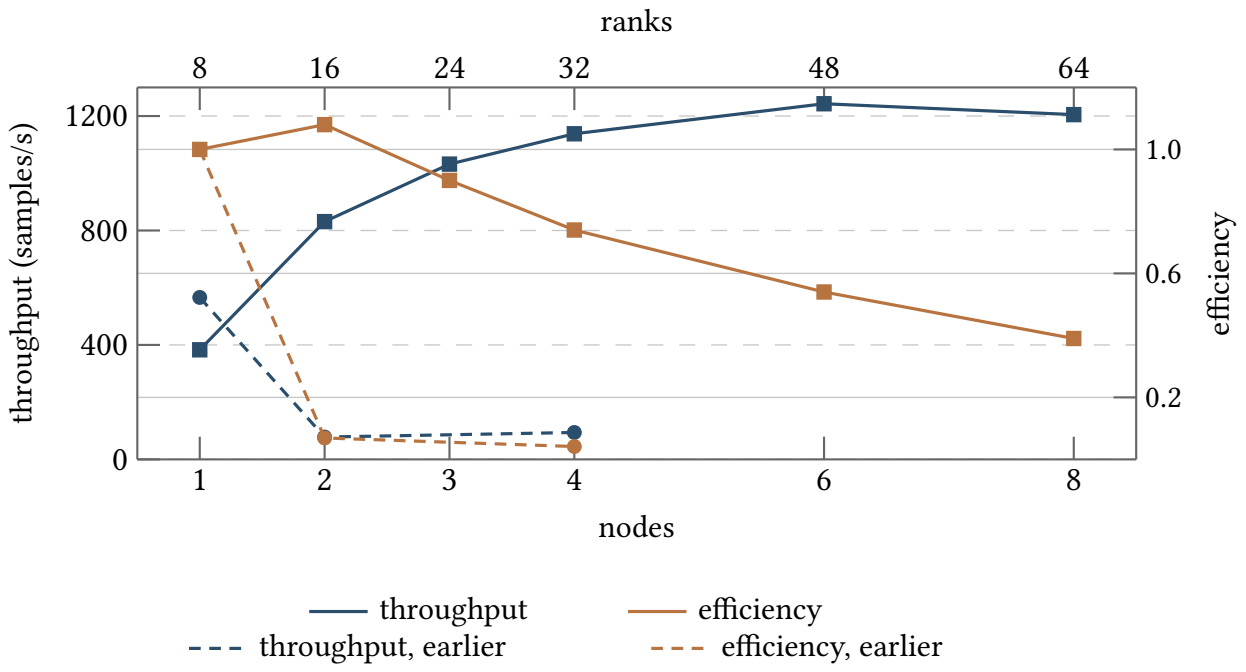
\begin{figure}[t]
  \centering
  \def\fwPlotH{70pt}
\providecolor{stblue}{RGB}{70,130,180}
\providecolor{storange}{RGB}{170,92,30}
\colorlet{fw-ct}{stblue!60!black}   \colorlet{fw-ce}{storange!85}       \begin{tikzpicture}
  \tikzset{
    fw-final/.style={line width=0.6pt, solid, mark=square*, mark size=1.15pt,
      mark options={solid}},
    fw-early/.style={line width=0.6pt, dashed, dash pattern=on 2.2pt off 1.6pt,
      mark=*, mark size=1.1pt, mark options={solid}},
  }
  \pgfplotsset{set layers,
    fw-axis/.style={width=188pt, height=\fwPlotH, scale only axis,
      xmin=0.5, xmax=8.5, xtick={1,2,3,4,6,8},
      tick align=inside, tick style={draw=black!60, line width=0.4pt},
      tick label style={font=\scriptsize, inner sep=1.5pt},
      label style={font=\scriptsize},
      axis line style={draw=black!60, line width=0.4pt}},
  }
\begin{axis}[fw-axis, name=ax,
      axis y line*=left, axis x line*=bottom,
      ymin=0, ymax=1300, ytick={0,400,800,1200}, ymajorgrids,
      grid style={dashed, draw=black!22, line width=0.25pt},
      yticklabel style={/pgf/number format/1000 sep={}},
      ylabel={throughput (samples/s)}, xlabel={nodes}]
    \addplot[fw-final, color=fw-ct] coordinates {
      (1,383) (2,831) (3,1032) (4,1138) (6,1243) (8,1205)};
    \addplot[fw-early, color=fw-ct] coordinates {
      (1,566) (2,78) (4,94)};
  \end{axis}
\begin{axis}[fw-axis, axis y line*=right, axis x line=none,
      ymin=0, ymax=1.2, ytick={0.2,0.6,1.0}, ymajorgrids,
      yticklabels={0.2,0.6,1.0},
      grid style={solid, draw=black!22, line width=0.25pt},
      ylabel={efficiency}]
    \addplot[fw-final, color=fw-ce] coordinates {
      (1,1.00) (2,1.08) (3,0.90) (4,0.74) (6,0.54) (8,0.39)};
    \addplot[fw-early, color=fw-ce] coordinates {
      (1,1.00) (2,0.069) (4,0.0415)};
  \end{axis}
\begin{axis}[width=188pt, height=\fwPlotH, scale only axis,
      xmin=4, xmax=68, xtick={8,16,24,32,48,64},
      ymin=0, ymax=1, ytick=\empty,
      tick align=inside, tick style={draw=black!60, line width=0.4pt},
      tick label style={font=\scriptsize, inner sep=1.5pt}, label style={font=\scriptsize},
      axis line style={draw=black!60, line width=0.4pt},
      axis x line*=top, axis y line=none, xlabel={ranks}]
    \addplot[draw=none] coordinates {(4,0) (68,1)};
  \end{axis}
\node[anchor=north, inner sep=0] (fwlegA) at ($(ax.outer south)+(0,-8pt)$) {\tikz[x=1pt,y=1pt]{\draw[fw-final, color=fw-ct] (0,0) -- (11pt,0);
      \node[anchor=west, font=\scriptsize] at (13pt,0) {throughput};
      \draw[fw-final, color=fw-ce] (60pt,0) -- (71pt,0);
      \node[anchor=west, font=\scriptsize] at (73pt,0) {efficiency};
    }};
  \node[anchor=north, inner sep=0] (fwlegB) at ($(fwlegA.south)+(0,-1pt)$) {\tikz[x=1pt,y=1pt]{\draw[fw-early, color=fw-ct] (0,0) -- (11pt,0);
      \node[anchor=west, font=\scriptsize] at (13pt,0) {throughput, earlier};
      \draw[fw-early, color=fw-ce] (87pt,0) -- (98pt,0);
      \node[anchor=west, font=\scriptsize] at (100pt,0) {efficiency, earlier};
    }};
\end{tikzpicture}
   \caption{Full-node scaling on Frontier. Throughput (left) and parallel
  efficiency (right), each curve relative to its own single-node leg. Solid
  squares: the final pinned CXI run; dashed circles: the earlier unpinned
  socket run (1, 2 and 4 nodes).}
  \Description{Two-axis line plot of full-node scaling on Frontier: the
  throughput rises from 383 to 1243 samples per second between one and six
  nodes and falls to 1205 at eight, while efficiency falls from 1.0 to 0.39;
  a dashed earlier socket curve drops from 566 samples per second at one node
  to 78 at two nodes.}
  \label{fig:scaling}
\end{figure}

The second workload was a distributed-data-parallel training study on the
in-transit model, reading stored simulation output from disk:
\num{58095448} parameters, batches of eight $48^3$ samples, eight epochs of ten
batches with the first discarded as warm-up. A dedicated single node measured
the unpinned scale: its eight \glspl{gpu} reached \num{566} samples per second,
half the ideal rate, because batch preparation is \gls{cpu}-side. In a controlled A/B with eight
ranks, one per \gls{gpu}, binding each rank to seven \glspl{cpu} lengthened the
steady epoch from 1.130 to 1.576 seconds; the full-node study used its own
pinned single-node leg (\num{383} samples per second) as the reference. The
first cross-node attempts fell short twice: with sockets, sixteen ranks on two
nodes ran at a fifth of the reference, and the site's aws-ofi-nccl
plugin crashed or hung every rank. The agent reported the crash, and the next
turn's instruction was to get a backtrace with a debugger; it built the plugin
with debug symbols and traced the fault under \texttt{gdb} to libfabric's
memory-monitor error path, which could not open \texttt{/dev/kdreg2}, a
node-local device the container did not bind; the human added it, and the
collectives completed. The failure existed only because the client ran in a
container, but similar issues are common when bringing new code to a new system
and \emph{often take weeks}; here it took about a day, a small fraction of it
human time. With the device
bound and one task per rank pinned to seven \glspl{cpu}, one eight-node
allocation swept every node count in Figure~\ref{fig:scaling}: throughput rose
to six nodes and was no higher at eight, where it retained four tenths of linear
scaling. The gradient exchange was not the bottleneck: a direct RCCL all-reduce
over CXI moved the \SI{221.6}{\mebi\byte} fp32 gradient in
\SIrange{5}{6}{\milli\second} at 64 ranks, a few percent of the
\SI{0.425}{\second} eight-node step.

\section{Summary and Outlook}
\label{sec:conclusion}

We presented \textsc{Slurmtainer}, a userland broker that makes autonomous
agents usable on supercomputers without handing them the machine. The payload
runs in a container, the authority is a token with explicit ceilings and rate
limits, read and control are scoped to its own jobs, the jail holds no live
scheduler credential, and authenticated services go through a
credential proxy. It needs no administrator and leaves the scheduler the
authority. We demonstrated an agent debugging and evaluating its
\textsc{Slurmtainer}
environment on Frontier. Agents built
the system from inside the containers it launches.
A scientist can thus delegate a bring-up or tuning campaign---including its
parameters---without handing over the full account.

\subsection{Limitations}
\label{sec:limitations}

The token bounds what an agent may ask for, but a hostile payload is still a
full user process and can burn resources at the configured rate.
The jail is as tight as the bind list: an agent can damage all data it can write
to and---with internet access, our default assumption---can exfiltrate all
data it can read.
Redirection is out of scope, and we do not
evaluate the site's egress policy.

\subsection{Outlook}
\label{sec:outlook}

Our implementation targets \textsc{Slurm}, which our sites run and which is
widely used. However, the same design could serve other schedulers behind the
same shim. We used \textsf{OpenCode} as the agent harness, but
\textsc{Slurmtainer} is agnostic to what the client executes: any harness with
shell tool use works with \textsc{Slurmtainer} unchanged.
We will continue to improve coverage of \textsc{Slurm}'s interface, including
client-facing behavior, to minimize cases where an agent is confused by behavior
it has not seen during training and to reduce token consumption. We will also
investigate options to integrate dynamic, client-controlled token attenuation,
to let agents further restrict payloads or distributed sub-agents.

\subsection*{Artifacts and reproducibility}
The development version of the code is hosted at
\url{https://codebase.helmholtz.cloud/ml4photonsandcomplexsystems/infrastructure/opencodecontainer};
the version described in this paper is published at
\url{https://doi.org/10.14278/rodare.5152}.

\section*{Acknowledgments}
This research was supported by Laserlab-Europe EU-H2020 GA no.~871124 and the
European Union through Grant Agreement No.~101093261 (Plasma-PEPSC).

This research used resources of the Oak Ridge Leadership Computing Facility at
the Oak Ridge National Laboratory, supported by the Office of Science of the
U.S. Department of Energy under Contract No.~DE-AC05-00OR22725. This work was
supported in part by the OLCF Center for Accelerated Application Readiness
(CAAR) program.

This research was supported by the Helmholtz Association Initiative and
Networking Fund in the frame of Helmholtz AI and the project NEOPIC
(ZT-I-PF-5-229).

\bibliographystyle{ACM-Reference-Format}

\end{document}